\pdfoutput=1
\documentclass[10pt,twocolumn]{article}

\usepackage[a4paper,margin=0.72in,columnsep=0.28in]{geometry}
\usepackage[T1]{fontenc}
\usepackage{microtype}
\usepackage{booktabs}
\usepackage{graphicx}
\usepackage{amsmath}
\usepackage{xcolor}
\usepackage[numbers,sort&compress]{natbib}
\usepackage{tikz}
\usetikzlibrary{arrows.meta,positioning,fit,backgrounds}
\usepackage[hidelinks]{hyperref}
\usepackage{xurl}  
\usepackage{caption}

\makeatletter
\newcommand{\resdef}[5]{\expandafter\gdef\csname R@#1@#2@#3@#4\endcsname{#5}}
\newcommand{\res}[4]{\@ifundefined{R@#1@#2@#3@#4}{\textbf{??}}{\csname R@#1@#2@#3@#4\endcsname}}
\makeatother
\resdef{sm8650fiqa}{exact}{scan}{recall}{1.000}
\resdef{sm8650fiqa}{exact}{scan}{ms}{2.78}
\resdef{sm8650fiqa}{exact}{scan}{pninetyfive}{4.30}
\resdef{sm8650fiqa}{edgevdbheur}{build}{s}{70}
\resdef{sm8650fiqa}{edgevdbheur}{16}{recall}{0.940}
\resdef{sm8650fiqa}{edgevdbheur}{16}{ms}{0.17}
\resdef{sm8650fiqa}{edgevdbheur}{16}{pninetyfive}{0.26}
\resdef{sm8650fiqa}{edgevdbheur}{32}{recall}{0.976}
\resdef{sm8650fiqa}{edgevdbheur}{32}{ms}{0.28}
\resdef{sm8650fiqa}{edgevdbheur}{32}{pninetyfive}{0.39}
\resdef{sm8650fiqa}{edgevdbheur}{64}{recall}{0.994}
\resdef{sm8650fiqa}{edgevdbheur}{64}{ms}{0.48}
\resdef{sm8650fiqa}{edgevdbheur}{64}{pninetyfive}{0.65}
\resdef{sm8650fiqa}{edgevdbheur}{128}{recall}{0.998}
\resdef{sm8650fiqa}{edgevdbheur}{128}{ms}{0.66}
\resdef{sm8650fiqa}{edgevdbheur}{128}{pninetyfive}{1.28}
\resdef{sm8650fiqa}{edgevdbheur}{256}{recall}{0.999}
\resdef{sm8650fiqa}{edgevdbheur}{256}{ms}{1.52}
\resdef{sm8650fiqa}{edgevdbheur}{256}{pninetyfive}{2.03}
\resdef{sm8650fiqa}{edgevdbheurint8}{16}{recall}{0.976}
\resdef{sm8650fiqa}{edgevdbheurint8}{16}{ms}{0.37}
\resdef{sm8650fiqa}{edgevdbheurint8}{16}{pninetyfive}{0.54}
\resdef{sm8650fiqa}{edgevdbheurint8}{32}{recall}{0.994}
\resdef{sm8650fiqa}{edgevdbheurint8}{32}{ms}{0.65}
\resdef{sm8650fiqa}{edgevdbheurint8}{32}{pninetyfive}{0.87}
\resdef{sm8650fiqa}{edgevdbheurint8}{64}{recall}{0.998}
\resdef{sm8650fiqa}{edgevdbheurint8}{64}{ms}{1.11}
\resdef{sm8650fiqa}{edgevdbheurint8}{64}{pninetyfive}{1.48}
\resdef{sm8650fiqa}{edgevdbheurint8}{128}{recall}{0.999}
\resdef{sm8650fiqa}{edgevdbheurint8}{128}{ms}{2.01}
\resdef{sm8650fiqa}{edgevdbheurint8}{128}{pninetyfive}{3.00}
\resdef{sm8650fiqa}{edgevdbheurint8}{256}{recall}{1.000}
\resdef{sm8650fiqa}{edgevdbheurint8}{256}{ms}{3.53}
\resdef{sm8650fiqa}{edgevdbheurint8}{256}{pninetyfive}{4.62}
\resdef{sm8650fiqa}{edgevdbsimple}{build}{s}{59}
\resdef{sm8650fiqa}{edgevdbsimple}{16}{recall}{0.889}
\resdef{sm8650fiqa}{edgevdbsimple}{16}{ms}{0.15}
\resdef{sm8650fiqa}{edgevdbsimple}{16}{pninetyfive}{0.25}
\resdef{sm8650fiqa}{edgevdbsimple}{32}{recall}{0.949}
\resdef{sm8650fiqa}{edgevdbsimple}{32}{ms}{0.23}
\resdef{sm8650fiqa}{edgevdbsimple}{32}{pninetyfive}{0.36}
\resdef{sm8650fiqa}{edgevdbsimple}{64}{recall}{0.978}
\resdef{sm8650fiqa}{edgevdbsimple}{64}{ms}{0.38}
\resdef{sm8650fiqa}{edgevdbsimple}{64}{pninetyfive}{0.57}
\resdef{sm8650fiqa}{edgevdbsimple}{128}{recall}{0.990}
\resdef{sm8650fiqa}{edgevdbsimple}{128}{ms}{0.67}
\resdef{sm8650fiqa}{edgevdbsimple}{128}{pninetyfive}{0.96}
\resdef{sm8650fiqa}{edgevdbsimple}{256}{recall}{0.995}
\resdef{sm8650fiqa}{edgevdbsimple}{256}{ms}{1.16}
\resdef{sm8650fiqa}{edgevdbsimple}{256}{pninetyfive}{1.69}
\resdef{sm8650fiqa}{hnswlib}{build}{s}{153}
\resdef{sm8650fiqa}{hnswlib}{16}{recall}{0.899}
\resdef{sm8650fiqa}{hnswlib}{16}{ms}{0.26}
\resdef{sm8650fiqa}{hnswlib}{16}{pninetyfive}{0.38}
\resdef{sm8650fiqa}{hnswlib}{32}{recall}{0.958}
\resdef{sm8650fiqa}{hnswlib}{32}{ms}{0.43}
\resdef{sm8650fiqa}{hnswlib}{32}{pninetyfive}{0.61}
\resdef{sm8650fiqa}{hnswlib}{64}{recall}{0.989}
\resdef{sm8650fiqa}{hnswlib}{64}{ms}{0.72}
\resdef{sm8650fiqa}{hnswlib}{64}{pninetyfive}{0.94}
\resdef{sm8650fiqa}{hnswlib}{128}{recall}{0.996}
\resdef{sm8650fiqa}{hnswlib}{128}{ms}{1.27}
\resdef{sm8650fiqa}{hnswlib}{128}{pninetyfive}{1.61}
\resdef{sm8650fiqa}{hnswlib}{256}{recall}{1.000}
\resdef{sm8650fiqa}{hnswlib}{256}{ms}{2.23}
\resdef{sm8650fiqa}{hnswlib}{256}{pninetyfive}{2.85}
\resdef{sm8650fiqa}{zvec}{build}{s}{52}
\resdef{sm8650fiqa}{zvec}{16}{recall}{0.903}
\resdef{sm8650fiqa}{zvec}{16}{ms}{0.35}
\resdef{sm8650fiqa}{zvec}{16}{pninetyfive}{0.81}
\resdef{sm8650fiqa}{zvec}{32}{recall}{0.965}
\resdef{sm8650fiqa}{zvec}{32}{ms}{0.65}
\resdef{sm8650fiqa}{zvec}{32}{pninetyfive}{1.19}
\resdef{sm8650fiqa}{zvec}{64}{recall}{0.990}
\resdef{sm8650fiqa}{zvec}{64}{ms}{0.96}
\resdef{sm8650fiqa}{zvec}{64}{pninetyfive}{1.93}
\resdef{sm8650fiqa}{zvec}{128}{recall}{0.998}
\resdef{sm8650fiqa}{zvec}{128}{ms}{1.05}
\resdef{sm8650fiqa}{zvec}{128}{pninetyfive}{2.07}
\resdef{sm8650fiqa}{zvec}{256}{recall}{1.000}
\resdef{sm8650fiqa}{zvec}{256}{ms}{1.15}
\resdef{sm8650fiqa}{zvec}{256}{pninetyfive}{2.54}
\resdef{sm8650fiqa}{sqlitevec}{build}{s}{1}
\resdef{sm8650fiqa}{sqlitevec}{scan}{recall}{1.000}
\resdef{sm8650fiqa}{sqlitevec}{scan}{ms}{42.64}
\resdef{sm8650fiqa}{sqlitevec}{scan}{pninetyfive}{44.81}
\resdef{sm8650scifact}{exact}{scan}{recall}{1.000}
\resdef{sm8650scifact}{exact}{scan}{ms}{0.16}
\resdef{sm8650scifact}{exact}{scan}{pninetyfive}{0.45}
\resdef{sm8650scifact}{edgevdbheur}{build}{s}{1}
\resdef{sm8650scifact}{edgevdbheur}{16}{recall}{0.962}
\resdef{sm8650scifact}{edgevdbheur}{16}{ms}{0.03}
\resdef{sm8650scifact}{edgevdbheur}{16}{pninetyfive}{0.06}
\resdef{sm8650scifact}{edgevdbheur}{32}{recall}{0.987}
\resdef{sm8650scifact}{edgevdbheur}{32}{ms}{0.05}
\resdef{sm8650scifact}{edgevdbheur}{32}{pninetyfive}{0.06}
\resdef{sm8650scifact}{edgevdbheur}{64}{recall}{0.996}
\resdef{sm8650scifact}{edgevdbheur}{64}{ms}{0.08}
\resdef{sm8650scifact}{edgevdbheur}{64}{pninetyfive}{0.15}
\resdef{sm8650scifact}{edgevdbheur}{128}{recall}{1.000}
\resdef{sm8650scifact}{edgevdbheur}{128}{ms}{0.17}
\resdef{sm8650scifact}{edgevdbheur}{128}{pninetyfive}{0.44}
\resdef{sm8650scifact}{edgevdbheur}{256}{recall}{1.000}
\resdef{sm8650scifact}{edgevdbheur}{256}{ms}{0.33}
\resdef{sm8650scifact}{edgevdbheur}{256}{pninetyfive}{0.75}
\resdef{sm8650scifact}{edgevdbheurint8}{16}{recall}{0.987}
\resdef{sm8650scifact}{edgevdbheurint8}{16}{ms}{0.12}
\resdef{sm8650scifact}{edgevdbheurint8}{16}{pninetyfive}{0.17}
\resdef{sm8650scifact}{edgevdbheurint8}{32}{recall}{0.996}
\resdef{sm8650scifact}{edgevdbheurint8}{32}{ms}{0.24}
\resdef{sm8650scifact}{edgevdbheurint8}{32}{pninetyfive}{0.33}
\resdef{sm8650scifact}{edgevdbheurint8}{64}{recall}{1.000}
\resdef{sm8650scifact}{edgevdbheurint8}{64}{ms}{0.40}
\resdef{sm8650scifact}{edgevdbheurint8}{64}{pninetyfive}{0.53}
\resdef{sm8650scifact}{edgevdbheurint8}{128}{recall}{1.000}
\resdef{sm8650scifact}{edgevdbheurint8}{128}{ms}{0.65}
\resdef{sm8650scifact}{edgevdbheurint8}{128}{pninetyfive}{0.85}
\resdef{sm8650scifact}{edgevdbheurint8}{256}{recall}{1.000}
\resdef{sm8650scifact}{edgevdbheurint8}{256}{ms}{1.04}
\resdef{sm8650scifact}{edgevdbheurint8}{256}{pninetyfive}{1.31}
\resdef{sm8650scifact}{edgevdbsimple}{build}{s}{1}
\resdef{sm8650scifact}{edgevdbsimple}{16}{recall}{0.930}
\resdef{sm8650scifact}{edgevdbsimple}{16}{ms}{0.04}
\resdef{sm8650scifact}{edgevdbsimple}{16}{pninetyfive}{0.08}
\resdef{sm8650scifact}{edgevdbsimple}{32}{recall}{0.970}
\resdef{sm8650scifact}{edgevdbsimple}{32}{ms}{0.05}
\resdef{sm8650scifact}{edgevdbsimple}{32}{pninetyfive}{0.07}
\resdef{sm8650scifact}{edgevdbsimple}{64}{recall}{0.987}
\resdef{sm8650scifact}{edgevdbsimple}{64}{ms}{0.10}
\resdef{sm8650scifact}{edgevdbsimple}{64}{pninetyfive}{0.14}
\resdef{sm8650scifact}{edgevdbsimple}{128}{recall}{0.994}
\resdef{sm8650scifact}{edgevdbsimple}{128}{ms}{0.20}
\resdef{sm8650scifact}{edgevdbsimple}{128}{pninetyfive}{0.30}
\resdef{sm8650scifact}{edgevdbsimple}{256}{recall}{0.999}
\resdef{sm8650scifact}{edgevdbsimple}{256}{ms}{0.32}
\resdef{sm8650scifact}{edgevdbsimple}{256}{pninetyfive}{0.49}
\resdef{sm8650scifact}{hnswlib}{build}{s}{4}
\resdef{sm8650scifact}{hnswlib}{16}{recall}{0.942}
\resdef{sm8650scifact}{hnswlib}{16}{ms}{0.15}
\resdef{sm8650scifact}{hnswlib}{16}{pninetyfive}{0.22}
\resdef{sm8650scifact}{hnswlib}{32}{recall}{0.980}
\resdef{sm8650scifact}{hnswlib}{32}{ms}{0.23}
\resdef{sm8650scifact}{hnswlib}{32}{pninetyfive}{0.32}
\resdef{sm8650scifact}{hnswlib}{64}{recall}{0.995}
\resdef{sm8650scifact}{hnswlib}{64}{ms}{0.38}
\resdef{sm8650scifact}{hnswlib}{64}{pninetyfive}{0.53}
\resdef{sm8650scifact}{hnswlib}{128}{recall}{0.999}
\resdef{sm8650scifact}{hnswlib}{128}{ms}{0.62}
\resdef{sm8650scifact}{hnswlib}{128}{pninetyfive}{0.82}
\resdef{sm8650scifact}{hnswlib}{256}{recall}{1.000}
\resdef{sm8650scifact}{hnswlib}{256}{ms}{1.03}
\resdef{sm8650scifact}{hnswlib}{256}{pninetyfive}{1.29}
\resdef{sm8650scifact}{zvec}{build}{s}{1}
\resdef{sm8650scifact}{zvec}{16}{recall}{0.947}
\resdef{sm8650scifact}{zvec}{16}{ms}{0.42}
\resdef{sm8650scifact}{zvec}{16}{pninetyfive}{1.25}
\resdef{sm8650scifact}{zvec}{32}{recall}{0.983}
\resdef{sm8650scifact}{zvec}{32}{ms}{0.84}
\resdef{sm8650scifact}{zvec}{32}{pninetyfive}{2.00}
\resdef{sm8650scifact}{zvec}{64}{recall}{0.994}
\resdef{sm8650scifact}{zvec}{64}{ms}{0.99}
\resdef{sm8650scifact}{zvec}{64}{pninetyfive}{1.99}
\resdef{sm8650scifact}{zvec}{128}{recall}{0.998}
\resdef{sm8650scifact}{zvec}{128}{ms}{1.15}
\resdef{sm8650scifact}{zvec}{128}{pninetyfive}{2.26}
\resdef{sm8650scifact}{zvec}{256}{recall}{1.000}
\resdef{sm8650scifact}{zvec}{256}{ms}{1.50}
\resdef{sm8650scifact}{zvec}{256}{pninetyfive}{2.87}
\resdef{sm8650scifact}{sqlitevec}{build}{s}{0}
\resdef{sm8650scifact}{sqlitevec}{scan}{recall}{1.000}
\resdef{sm8650scifact}{sqlitevec}{scan}{ms}{3.93}
\resdef{sm8650scifact}{sqlitevec}{scan}{pninetyfive}{4.23}
\resdef{sm6375fiqa}{exact}{scan}{recall}{1.000}
\resdef{sm6375fiqa}{exact}{scan}{ms}{7.50}
\resdef{sm6375fiqa}{exact}{scan}{pninetyfive}{8.83}
\resdef{sm6375fiqa}{edgevdbheur}{build}{s}{104}
\resdef{sm6375fiqa}{edgevdbheur}{16}{recall}{0.940}
\resdef{sm6375fiqa}{edgevdbheur}{16}{ms}{0.22}
\resdef{sm6375fiqa}{edgevdbheur}{16}{pninetyfive}{0.30}
\resdef{sm6375fiqa}{edgevdbheur}{32}{recall}{0.976}
\resdef{sm6375fiqa}{edgevdbheur}{32}{ms}{0.35}
\resdef{sm6375fiqa}{edgevdbheur}{32}{pninetyfive}{0.46}
\resdef{sm6375fiqa}{edgevdbheur}{64}{recall}{0.994}
\resdef{sm6375fiqa}{edgevdbheur}{64}{ms}{0.61}
\resdef{sm6375fiqa}{edgevdbheur}{64}{pninetyfive}{0.80}
\resdef{sm6375fiqa}{edgevdbheur}{128}{recall}{0.998}
\resdef{sm6375fiqa}{edgevdbheur}{128}{ms}{1.06}
\resdef{sm6375fiqa}{edgevdbheur}{128}{pninetyfive}{1.40}
\resdef{sm6375fiqa}{edgevdbheur}{256}{recall}{0.999}
\resdef{sm6375fiqa}{edgevdbheur}{256}{ms}{1.94}
\resdef{sm6375fiqa}{edgevdbheur}{256}{pninetyfive}{2.56}
\resdef{sm6375fiqa}{edgevdbheurint8}{16}{recall}{0.976}
\resdef{sm6375fiqa}{edgevdbheurint8}{16}{ms}{0.40}
\resdef{sm6375fiqa}{edgevdbheurint8}{16}{pninetyfive}{0.50}
\resdef{sm6375fiqa}{edgevdbheurint8}{32}{recall}{0.994}
\resdef{sm6375fiqa}{edgevdbheurint8}{32}{ms}{0.68}
\resdef{sm6375fiqa}{edgevdbheurint8}{32}{pninetyfive}{0.86}
\resdef{sm6375fiqa}{edgevdbheurint8}{64}{recall}{0.998}
\resdef{sm6375fiqa}{edgevdbheurint8}{64}{ms}{1.19}
\resdef{sm6375fiqa}{edgevdbheurint8}{64}{pninetyfive}{1.53}
\resdef{sm6375fiqa}{edgevdbheurint8}{128}{recall}{0.999}
\resdef{sm6375fiqa}{edgevdbheurint8}{128}{ms}{2.14}
\resdef{sm6375fiqa}{edgevdbheurint8}{128}{pninetyfive}{2.72}
\resdef{sm6375fiqa}{edgevdbheurint8}{256}{recall}{1.000}
\resdef{sm6375fiqa}{edgevdbheurint8}{256}{ms}{3.83}
\resdef{sm6375fiqa}{edgevdbheurint8}{256}{pninetyfive}{4.86}
\resdef{sm6375fiqa}{edgevdbsimple}{build}{s}{89}
\resdef{sm6375fiqa}{edgevdbsimple}{16}{recall}{0.889}
\resdef{sm6375fiqa}{edgevdbsimple}{16}{ms}{0.19}
\resdef{sm6375fiqa}{edgevdbsimple}{16}{pninetyfive}{0.30}
\resdef{sm6375fiqa}{edgevdbsimple}{32}{recall}{0.949}
\resdef{sm6375fiqa}{edgevdbsimple}{32}{ms}{0.29}
\resdef{sm6375fiqa}{edgevdbsimple}{32}{pninetyfive}{0.43}
\resdef{sm6375fiqa}{edgevdbsimple}{64}{recall}{0.978}
\resdef{sm6375fiqa}{edgevdbsimple}{64}{ms}{0.49}
\resdef{sm6375fiqa}{edgevdbsimple}{64}{pninetyfive}{0.69}
\resdef{sm6375fiqa}{edgevdbsimple}{128}{recall}{0.990}
\resdef{sm6375fiqa}{edgevdbsimple}{128}{ms}{0.89}
\resdef{sm6375fiqa}{edgevdbsimple}{128}{pninetyfive}{1.26}
\resdef{sm6375fiqa}{edgevdbsimple}{256}{recall}{0.995}
\resdef{sm6375fiqa}{edgevdbsimple}{256}{ms}{1.56}
\resdef{sm6375fiqa}{edgevdbsimple}{256}{pninetyfive}{2.20}
\resdef{sm6375fiqa}{hnswlib}{build}{s}{110}
\resdef{sm6375fiqa}{hnswlib}{16}{recall}{0.899}
\resdef{sm6375fiqa}{hnswlib}{16}{ms}{0.27}
\resdef{sm6375fiqa}{hnswlib}{16}{pninetyfive}{0.36}
\resdef{sm6375fiqa}{hnswlib}{32}{recall}{0.958}
\resdef{sm6375fiqa}{hnswlib}{32}{ms}{0.44}
\resdef{sm6375fiqa}{hnswlib}{32}{pninetyfive}{0.56}
\resdef{sm6375fiqa}{hnswlib}{64}{recall}{0.989}
\resdef{sm6375fiqa}{hnswlib}{64}{ms}{0.73}
\resdef{sm6375fiqa}{hnswlib}{64}{pninetyfive}{0.91}
\resdef{sm6375fiqa}{hnswlib}{128}{recall}{0.996}
\resdef{sm6375fiqa}{hnswlib}{128}{ms}{1.28}
\resdef{sm6375fiqa}{hnswlib}{128}{pninetyfive}{1.60}
\resdef{sm6375fiqa}{hnswlib}{256}{recall}{1.000}
\resdef{sm6375fiqa}{hnswlib}{256}{ms}{2.20}
\resdef{sm6375fiqa}{hnswlib}{256}{pninetyfive}{2.79}
\resdef{sm6375fiqa}{zvec}{build}{s}{81}
\resdef{sm6375fiqa}{zvec}{16}{recall}{0.906}
\resdef{sm6375fiqa}{zvec}{16}{ms}{0.53}
\resdef{sm6375fiqa}{zvec}{16}{pninetyfive}{0.92}
\resdef{sm6375fiqa}{zvec}{32}{recall}{0.963}
\resdef{sm6375fiqa}{zvec}{32}{ms}{0.60}
\resdef{sm6375fiqa}{zvec}{32}{pninetyfive}{0.96}
\resdef{sm6375fiqa}{zvec}{64}{recall}{0.989}
\resdef{sm6375fiqa}{zvec}{64}{ms}{0.81}
\resdef{sm6375fiqa}{zvec}{64}{pninetyfive}{1.23}
\resdef{sm6375fiqa}{zvec}{128}{recall}{0.997}
\resdef{sm6375fiqa}{zvec}{128}{ms}{1.18}
\resdef{sm6375fiqa}{zvec}{128}{pninetyfive}{1.65}
\resdef{sm6375fiqa}{zvec}{256}{recall}{0.999}
\resdef{sm6375fiqa}{zvec}{256}{ms}{1.84}
\resdef{sm6375fiqa}{zvec}{256}{pninetyfive}{2.42}
\resdef{sm6375fiqa}{sqlitevec}{build}{s}{1}
\resdef{sm6375fiqa}{sqlitevec}{scan}{recall}{1.000}
\resdef{sm6375fiqa}{sqlitevec}{scan}{ms}{59.45}
\resdef{sm6375fiqa}{sqlitevec}{scan}{pninetyfive}{60.37}
\resdef{sm6375scifact}{exact}{scan}{recall}{1.000}
\resdef{sm6375scifact}{exact}{scan}{ms}{0.63}
\resdef{sm6375scifact}{exact}{scan}{pninetyfive}{0.77}
\resdef{sm6375scifact}{edgevdbheur}{build}{s}{5}
\resdef{sm6375scifact}{edgevdbheur}{16}{recall}{0.962}
\resdef{sm6375scifact}{edgevdbheur}{16}{ms}{0.14}
\resdef{sm6375scifact}{edgevdbheur}{16}{pninetyfive}{0.20}
\resdef{sm6375scifact}{edgevdbheur}{32}{recall}{0.987}
\resdef{sm6375scifact}{edgevdbheur}{32}{ms}{0.22}
\resdef{sm6375scifact}{edgevdbheur}{32}{pninetyfive}{0.31}
\resdef{sm6375scifact}{edgevdbheur}{64}{recall}{0.996}
\resdef{sm6375scifact}{edgevdbheur}{64}{ms}{0.39}
\resdef{sm6375scifact}{edgevdbheur}{64}{pninetyfive}{0.52}
\resdef{sm6375scifact}{edgevdbheur}{128}{recall}{1.000}
\resdef{sm6375scifact}{edgevdbheur}{128}{ms}{0.62}
\resdef{sm6375scifact}{edgevdbheur}{128}{pninetyfive}{0.82}
\resdef{sm6375scifact}{edgevdbheur}{256}{recall}{1.000}
\resdef{sm6375scifact}{edgevdbheur}{256}{ms}{1.01}
\resdef{sm6375scifact}{edgevdbheur}{256}{pninetyfive}{1.27}
\resdef{sm6375scifact}{edgevdbheurint8}{16}{recall}{0.987}
\resdef{sm6375scifact}{edgevdbheurint8}{16}{ms}{0.22}
\resdef{sm6375scifact}{edgevdbheurint8}{16}{pninetyfive}{0.30}
\resdef{sm6375scifact}{edgevdbheurint8}{32}{recall}{0.996}
\resdef{sm6375scifact}{edgevdbheurint8}{32}{ms}{0.38}
\resdef{sm6375scifact}{edgevdbheurint8}{32}{pninetyfive}{0.51}
\resdef{sm6375scifact}{edgevdbheurint8}{64}{recall}{1.000}
\resdef{sm6375scifact}{edgevdbheurint8}{64}{ms}{0.64}
\resdef{sm6375scifact}{edgevdbheurint8}{64}{pninetyfive}{0.81}
\resdef{sm6375scifact}{edgevdbheurint8}{128}{recall}{1.000}
\resdef{sm6375scifact}{edgevdbheurint8}{128}{ms}{1.06}
\resdef{sm6375scifact}{edgevdbheurint8}{128}{pninetyfive}{1.30}
\resdef{sm6375scifact}{edgevdbheurint8}{256}{recall}{1.000}
\resdef{sm6375scifact}{edgevdbheurint8}{256}{ms}{1.68}
\resdef{sm6375scifact}{edgevdbheurint8}{256}{pninetyfive}{2.04}
\resdef{sm6375scifact}{edgevdbsimple}{build}{s}{4}
\resdef{sm6375scifact}{edgevdbsimple}{16}{recall}{0.930}
\resdef{sm6375scifact}{edgevdbsimple}{16}{ms}{0.12}
\resdef{sm6375scifact}{edgevdbsimple}{16}{pninetyfive}{0.19}
\resdef{sm6375scifact}{edgevdbsimple}{32}{recall}{0.970}
\resdef{sm6375scifact}{edgevdbsimple}{32}{ms}{0.19}
\resdef{sm6375scifact}{edgevdbsimple}{32}{pninetyfive}{0.28}
\resdef{sm6375scifact}{edgevdbsimple}{64}{recall}{0.987}
\resdef{sm6375scifact}{edgevdbsimple}{64}{ms}{0.32}
\resdef{sm6375scifact}{edgevdbsimple}{64}{pninetyfive}{0.46}
\resdef{sm6375scifact}{edgevdbsimple}{128}{recall}{0.994}
\resdef{sm6375scifact}{edgevdbsimple}{128}{ms}{0.54}
\resdef{sm6375scifact}{edgevdbsimple}{128}{pninetyfive}{0.72}
\resdef{sm6375scifact}{edgevdbsimple}{256}{recall}{0.999}
\resdef{sm6375scifact}{edgevdbsimple}{256}{ms}{0.91}
\resdef{sm6375scifact}{edgevdbsimple}{256}{pninetyfive}{1.18}
\resdef{sm6375scifact}{hnswlib}{build}{s}{5}
\resdef{sm6375scifact}{hnswlib}{16}{recall}{0.942}
\resdef{sm6375scifact}{hnswlib}{16}{ms}{0.17}
\resdef{sm6375scifact}{hnswlib}{16}{pninetyfive}{0.24}
\resdef{sm6375scifact}{hnswlib}{32}{recall}{0.980}
\resdef{sm6375scifact}{hnswlib}{32}{ms}{0.28}
\resdef{sm6375scifact}{hnswlib}{32}{pninetyfive}{0.36}
\resdef{sm6375scifact}{hnswlib}{64}{recall}{0.995}
\resdef{sm6375scifact}{hnswlib}{64}{ms}{0.47}
\resdef{sm6375scifact}{hnswlib}{64}{pninetyfive}{0.58}
\resdef{sm6375scifact}{hnswlib}{128}{recall}{0.999}
\resdef{sm6375scifact}{hnswlib}{128}{ms}{0.78}
\resdef{sm6375scifact}{hnswlib}{128}{pninetyfive}{0.95}
\resdef{sm6375scifact}{hnswlib}{256}{recall}{1.000}
\resdef{sm6375scifact}{hnswlib}{256}{ms}{1.25}
\resdef{sm6375scifact}{hnswlib}{256}{pninetyfive}{1.48}
\resdef{sm6375scifact}{zvec}{build}{s}{4}
\resdef{sm6375scifact}{zvec}{16}{recall}{0.946}
\resdef{sm6375scifact}{zvec}{16}{ms}{0.43}
\resdef{sm6375scifact}{zvec}{16}{pninetyfive}{0.87}
\resdef{sm6375scifact}{zvec}{32}{recall}{0.982}
\resdef{sm6375scifact}{zvec}{32}{ms}{0.48}
\resdef{sm6375scifact}{zvec}{32}{pninetyfive}{0.85}
\resdef{sm6375scifact}{zvec}{64}{recall}{0.994}
\resdef{sm6375scifact}{zvec}{64}{ms}{0.61}
\resdef{sm6375scifact}{zvec}{64}{pninetyfive}{1.03}
\resdef{sm6375scifact}{zvec}{128}{recall}{0.998}
\resdef{sm6375scifact}{zvec}{128}{ms}{0.82}
\resdef{sm6375scifact}{zvec}{128}{pninetyfive}{1.34}
\resdef{sm6375scifact}{zvec}{256}{recall}{1.000}
\resdef{sm6375scifact}{zvec}{256}{ms}{1.11}
\resdef{sm6375scifact}{zvec}{256}{pninetyfive}{1.66}
\resdef{sm6375scifact}{sqlitevec}{build}{s}{0}
\resdef{sm6375scifact}{sqlitevec}{scan}{recall}{1.000}
\resdef{sm6375scifact}{sqlitevec}{scan}{ms}{5.78}
\resdef{sm6375scifact}{sqlitevec}{scan}{pninetyfive}{5.95}
\resdef{mt6877fiqa}{exact}{scan}{recall}{1.000}
\resdef{mt6877fiqa}{exact}{scan}{ms}{7.22}
\resdef{mt6877fiqa}{exact}{scan}{pninetyfive}{11.45}
\resdef{mt6877fiqa}{edgevdbheur}{build}{s}{105}
\resdef{mt6877fiqa}{edgevdbheur}{16}{recall}{0.940}
\resdef{mt6877fiqa}{edgevdbheur}{16}{ms}{0.22}
\resdef{mt6877fiqa}{edgevdbheur}{16}{pninetyfive}{0.32}
\resdef{mt6877fiqa}{edgevdbheur}{32}{recall}{0.976}
\resdef{mt6877fiqa}{edgevdbheur}{32}{ms}{0.34}
\resdef{mt6877fiqa}{edgevdbheur}{32}{pninetyfive}{0.45}
\resdef{mt6877fiqa}{edgevdbheur}{64}{recall}{0.994}
\resdef{mt6877fiqa}{edgevdbheur}{64}{ms}{0.61}
\resdef{mt6877fiqa}{edgevdbheur}{64}{pninetyfive}{0.78}
\resdef{mt6877fiqa}{edgevdbheur}{128}{recall}{0.998}
\resdef{mt6877fiqa}{edgevdbheur}{128}{ms}{1.05}
\resdef{mt6877fiqa}{edgevdbheur}{128}{pninetyfive}{1.37}
\resdef{mt6877fiqa}{edgevdbheur}{256}{recall}{0.999}
\resdef{mt6877fiqa}{edgevdbheur}{256}{ms}{2.19}
\resdef{mt6877fiqa}{edgevdbheur}{256}{pninetyfive}{3.08}
\resdef{mt6877fiqa}{edgevdbheurint8}{16}{recall}{0.976}
\resdef{mt6877fiqa}{edgevdbheurint8}{16}{ms}{0.41}
\resdef{mt6877fiqa}{edgevdbheurint8}{16}{pninetyfive}{0.59}
\resdef{mt6877fiqa}{edgevdbheurint8}{32}{recall}{0.994}
\resdef{mt6877fiqa}{edgevdbheurint8}{32}{ms}{0.70}
\resdef{mt6877fiqa}{edgevdbheurint8}{32}{pninetyfive}{0.96}
\resdef{mt6877fiqa}{edgevdbheurint8}{64}{recall}{0.998}
\resdef{mt6877fiqa}{edgevdbheurint8}{64}{ms}{1.23}
\resdef{mt6877fiqa}{edgevdbheurint8}{64}{pninetyfive}{1.69}
\resdef{mt6877fiqa}{edgevdbheurint8}{128}{recall}{0.999}
\resdef{mt6877fiqa}{edgevdbheurint8}{128}{ms}{2.25}
\resdef{mt6877fiqa}{edgevdbheurint8}{128}{pninetyfive}{3.01}
\resdef{mt6877fiqa}{edgevdbheurint8}{256}{recall}{1.000}
\resdef{mt6877fiqa}{edgevdbheurint8}{256}{ms}{4.12}
\resdef{mt6877fiqa}{edgevdbheurint8}{256}{pninetyfive}{5.37}
\resdef{mt6877fiqa}{edgevdbsimple}{build}{s}{87}
\resdef{mt6877fiqa}{edgevdbsimple}{16}{recall}{0.889}
\resdef{mt6877fiqa}{edgevdbsimple}{16}{ms}{0.18}
\resdef{mt6877fiqa}{edgevdbsimple}{16}{pninetyfive}{0.29}
\resdef{mt6877fiqa}{edgevdbsimple}{32}{recall}{0.949}
\resdef{mt6877fiqa}{edgevdbsimple}{32}{ms}{0.30}
\resdef{mt6877fiqa}{edgevdbsimple}{32}{pninetyfive}{0.45}
\resdef{mt6877fiqa}{edgevdbsimple}{64}{recall}{0.978}
\resdef{mt6877fiqa}{edgevdbsimple}{64}{ms}{0.50}
\resdef{mt6877fiqa}{edgevdbsimple}{64}{pninetyfive}{0.70}
\resdef{mt6877fiqa}{edgevdbsimple}{128}{recall}{0.990}
\resdef{mt6877fiqa}{edgevdbsimple}{128}{ms}{0.87}
\resdef{mt6877fiqa}{edgevdbsimple}{128}{pninetyfive}{1.20}
\resdef{mt6877fiqa}{edgevdbsimple}{256}{recall}{0.995}
\resdef{mt6877fiqa}{edgevdbsimple}{256}{ms}{1.66}
\resdef{mt6877fiqa}{edgevdbsimple}{256}{pninetyfive}{2.30}
\resdef{mt6877fiqa}{hnswlib}{build}{s}{108}
\resdef{mt6877fiqa}{hnswlib}{16}{recall}{0.899}
\resdef{mt6877fiqa}{hnswlib}{16}{ms}{0.26}
\resdef{mt6877fiqa}{hnswlib}{16}{pninetyfive}{0.40}
\resdef{mt6877fiqa}{hnswlib}{32}{recall}{0.958}
\resdef{mt6877fiqa}{hnswlib}{32}{ms}{0.40}
\resdef{mt6877fiqa}{hnswlib}{32}{pninetyfive}{0.50}
\resdef{mt6877fiqa}{hnswlib}{64}{recall}{0.989}
\resdef{mt6877fiqa}{hnswlib}{64}{ms}{0.67}
\resdef{mt6877fiqa}{hnswlib}{64}{pninetyfive}{0.81}
\resdef{mt6877fiqa}{hnswlib}{128}{recall}{0.996}
\resdef{mt6877fiqa}{hnswlib}{128}{ms}{1.17}
\resdef{mt6877fiqa}{hnswlib}{128}{pninetyfive}{1.43}
\resdef{mt6877fiqa}{hnswlib}{256}{recall}{1.000}
\resdef{mt6877fiqa}{hnswlib}{256}{ms}{2.01}
\resdef{mt6877fiqa}{hnswlib}{256}{pninetyfive}{2.53}
\resdef{mt6877fiqa}{zvec}{build}{s}{77}
\resdef{mt6877fiqa}{zvec}{16}{recall}{0.905}
\resdef{mt6877fiqa}{zvec}{16}{ms}{0.49}
\resdef{mt6877fiqa}{zvec}{16}{pninetyfive}{1.27}
\resdef{mt6877fiqa}{zvec}{32}{recall}{0.964}
\resdef{mt6877fiqa}{zvec}{32}{ms}{0.63}
\resdef{mt6877fiqa}{zvec}{32}{pninetyfive}{1.40}
\resdef{mt6877fiqa}{zvec}{64}{recall}{0.990}
\resdef{mt6877fiqa}{zvec}{64}{ms}{0.87}
\resdef{mt6877fiqa}{zvec}{64}{pninetyfive}{2.02}
\resdef{mt6877fiqa}{zvec}{128}{recall}{0.998}
\resdef{mt6877fiqa}{zvec}{128}{ms}{1.21}
\resdef{mt6877fiqa}{zvec}{128}{pninetyfive}{2.61}
\resdef{mt6877fiqa}{zvec}{256}{recall}{0.999}
\resdef{mt6877fiqa}{zvec}{256}{ms}{1.87}
\resdef{mt6877fiqa}{zvec}{256}{pninetyfive}{3.48}
\resdef{mt6877fiqa}{sqlitevec}{build}{s}{1}
\resdef{mt6877fiqa}{sqlitevec}{scan}{recall}{1.000}
\resdef{mt6877fiqa}{sqlitevec}{scan}{ms}{65.10}
\resdef{mt6877fiqa}{sqlitevec}{scan}{pninetyfive}{67.23}
\resdef{mt6877scifact}{exact}{scan}{recall}{1.000}
\resdef{mt6877scifact}{exact}{scan}{ms}{0.69}
\resdef{mt6877scifact}{exact}{scan}{pninetyfive}{2.21}
\resdef{mt6877scifact}{edgevdbheur}{build}{s}{5}
\resdef{mt6877scifact}{edgevdbheur}{16}{recall}{0.962}
\resdef{mt6877scifact}{edgevdbheur}{16}{ms}{0.13}
\resdef{mt6877scifact}{edgevdbheur}{16}{pninetyfive}{0.20}
\resdef{mt6877scifact}{edgevdbheur}{32}{recall}{0.987}
\resdef{mt6877scifact}{edgevdbheur}{32}{ms}{0.21}
\resdef{mt6877scifact}{edgevdbheur}{32}{pninetyfive}{0.31}
\resdef{mt6877scifact}{edgevdbheur}{64}{recall}{0.996}
\resdef{mt6877scifact}{edgevdbheur}{64}{ms}{0.37}
\resdef{mt6877scifact}{edgevdbheur}{64}{pninetyfive}{0.52}
\resdef{mt6877scifact}{edgevdbheur}{128}{recall}{1.000}
\resdef{mt6877scifact}{edgevdbheur}{128}{ms}{0.66}
\resdef{mt6877scifact}{edgevdbheur}{128}{pninetyfive}{0.89}
\resdef{mt6877scifact}{edgevdbheur}{256}{recall}{1.000}
\resdef{mt6877scifact}{edgevdbheur}{256}{ms}{1.17}
\resdef{mt6877scifact}{edgevdbheur}{256}{pninetyfive}{1.56}
\resdef{mt6877scifact}{edgevdbheurint8}{16}{recall}{0.987}
\resdef{mt6877scifact}{edgevdbheurint8}{16}{ms}{0.21}
\resdef{mt6877scifact}{edgevdbheurint8}{16}{pninetyfive}{0.31}
\resdef{mt6877scifact}{edgevdbheurint8}{32}{recall}{0.996}
\resdef{mt6877scifact}{edgevdbheurint8}{32}{ms}{0.36}
\resdef{mt6877scifact}{edgevdbheurint8}{32}{pninetyfive}{0.51}
\resdef{mt6877scifact}{edgevdbheurint8}{64}{recall}{1.000}
\resdef{mt6877scifact}{edgevdbheurint8}{64}{ms}{0.62}
\resdef{mt6877scifact}{edgevdbheurint8}{64}{pninetyfive}{0.81}
\resdef{mt6877scifact}{edgevdbheurint8}{128}{recall}{1.000}
\resdef{mt6877scifact}{edgevdbheurint8}{128}{ms}{1.09}
\resdef{mt6877scifact}{edgevdbheurint8}{128}{pninetyfive}{1.34}
\resdef{mt6877scifact}{edgevdbheurint8}{256}{recall}{1.000}
\resdef{mt6877scifact}{edgevdbheurint8}{256}{ms}{1.82}
\resdef{mt6877scifact}{edgevdbheurint8}{256}{pninetyfive}{2.09}
\resdef{mt6877scifact}{edgevdbsimple}{build}{s}{4}
\resdef{mt6877scifact}{edgevdbsimple}{16}{recall}{0.930}
\resdef{mt6877scifact}{edgevdbsimple}{16}{ms}{0.13}
\resdef{mt6877scifact}{edgevdbsimple}{16}{pninetyfive}{0.23}
\resdef{mt6877scifact}{edgevdbsimple}{32}{recall}{0.970}
\resdef{mt6877scifact}{edgevdbsimple}{32}{ms}{0.18}
\resdef{mt6877scifact}{edgevdbsimple}{32}{pninetyfive}{0.30}
\resdef{mt6877scifact}{edgevdbsimple}{64}{recall}{0.987}
\resdef{mt6877scifact}{edgevdbsimple}{64}{ms}{0.33}
\resdef{mt6877scifact}{edgevdbsimple}{64}{pninetyfive}{0.52}
\resdef{mt6877scifact}{edgevdbsimple}{128}{recall}{0.994}
\resdef{mt6877scifact}{edgevdbsimple}{128}{ms}{0.63}
\resdef{mt6877scifact}{edgevdbsimple}{128}{pninetyfive}{0.91}
\resdef{mt6877scifact}{edgevdbsimple}{256}{recall}{0.999}
\resdef{mt6877scifact}{edgevdbsimple}{256}{ms}{1.12}
\resdef{mt6877scifact}{edgevdbsimple}{256}{pninetyfive}{1.45}
\resdef{mt6877scifact}{hnswlib}{build}{s}{5}
\resdef{mt6877scifact}{hnswlib}{16}{recall}{0.942}
\resdef{mt6877scifact}{hnswlib}{16}{ms}{0.16}
\resdef{mt6877scifact}{hnswlib}{16}{pninetyfive}{0.24}
\resdef{mt6877scifact}{hnswlib}{32}{recall}{0.980}
\resdef{mt6877scifact}{hnswlib}{32}{ms}{0.27}
\resdef{mt6877scifact}{hnswlib}{32}{pninetyfive}{0.38}
\resdef{mt6877scifact}{hnswlib}{64}{recall}{0.995}
\resdef{mt6877scifact}{hnswlib}{64}{ms}{0.46}
\resdef{mt6877scifact}{hnswlib}{64}{pninetyfive}{0.59}
\resdef{mt6877scifact}{hnswlib}{128}{recall}{0.999}
\resdef{mt6877scifact}{hnswlib}{128}{ms}{0.81}
\resdef{mt6877scifact}{hnswlib}{128}{pninetyfive}{1.02}
\resdef{mt6877scifact}{hnswlib}{256}{recall}{1.000}
\resdef{mt6877scifact}{hnswlib}{256}{ms}{1.25}
\resdef{mt6877scifact}{hnswlib}{256}{pninetyfive}{1.56}
\resdef{mt6877scifact}{zvec}{build}{s}{4}
\resdef{mt6877scifact}{zvec}{16}{recall}{0.944}
\resdef{mt6877scifact}{zvec}{16}{ms}{1.03}
\resdef{mt6877scifact}{zvec}{16}{pninetyfive}{2.16}
\resdef{mt6877scifact}{zvec}{32}{recall}{0.983}
\resdef{mt6877scifact}{zvec}{32}{ms}{1.11}
\resdef{mt6877scifact}{zvec}{32}{pninetyfive}{2.24}
\resdef{mt6877scifact}{zvec}{64}{recall}{0.994}
\resdef{mt6877scifact}{zvec}{64}{ms}{1.65}
\resdef{mt6877scifact}{zvec}{64}{pninetyfive}{2.99}
\resdef{mt6877scifact}{zvec}{128}{recall}{0.999}
\resdef{mt6877scifact}{zvec}{128}{ms}{2.15}
\resdef{mt6877scifact}{zvec}{128}{pninetyfive}{3.09}
\resdef{mt6877scifact}{zvec}{256}{recall}{1.000}
\resdef{mt6877scifact}{zvec}{256}{ms}{1.92}
\resdef{mt6877scifact}{zvec}{256}{pninetyfive}{2.88}
\resdef{mt6877scifact}{sqlitevec}{build}{s}{0}
\resdef{mt6877scifact}{sqlitevec}{scan}{recall}{1.000}
\resdef{mt6877scifact}{sqlitevec}{scan}{ms}{6.30}
\resdef{mt6877scifact}{sqlitevec}{scan}{pninetyfive}{7.06}
\resdef{mt6855fiqa}{exact}{scan}{recall}{1.000}
\resdef{mt6855fiqa}{exact}{scan}{ms}{8.31}
\resdef{mt6855fiqa}{exact}{scan}{pninetyfive}{12.32}
\resdef{mt6855fiqa}{edgevdbheur}{build}{s}{117}
\resdef{mt6855fiqa}{edgevdbheur}{16}{recall}{0.940}
\resdef{mt6855fiqa}{edgevdbheur}{16}{ms}{0.24}
\resdef{mt6855fiqa}{edgevdbheur}{16}{pninetyfive}{0.33}
\resdef{mt6855fiqa}{edgevdbheur}{32}{recall}{0.976}
\resdef{mt6855fiqa}{edgevdbheur}{32}{ms}{0.41}
\resdef{mt6855fiqa}{edgevdbheur}{32}{pninetyfive}{0.58}
\resdef{mt6855fiqa}{edgevdbheur}{64}{recall}{0.994}
\resdef{mt6855fiqa}{edgevdbheur}{64}{ms}{0.72}
\resdef{mt6855fiqa}{edgevdbheur}{64}{pninetyfive}{0.92}
\resdef{mt6855fiqa}{edgevdbheur}{128}{recall}{0.998}
\resdef{mt6855fiqa}{edgevdbheur}{128}{ms}{1.17}
\resdef{mt6855fiqa}{edgevdbheur}{128}{pninetyfive}{1.53}
\resdef{mt6855fiqa}{edgevdbheur}{256}{recall}{0.999}
\resdef{mt6855fiqa}{edgevdbheur}{256}{ms}{2.23}
\resdef{mt6855fiqa}{edgevdbheur}{256}{pninetyfive}{2.89}
\resdef{mt6855fiqa}{edgevdbheurint8}{16}{recall}{0.976}
\resdef{mt6855fiqa}{edgevdbheurint8}{16}{ms}{0.44}
\resdef{mt6855fiqa}{edgevdbheurint8}{16}{pninetyfive}{0.56}
\resdef{mt6855fiqa}{edgevdbheurint8}{32}{recall}{0.994}
\resdef{mt6855fiqa}{edgevdbheurint8}{32}{ms}{0.75}
\resdef{mt6855fiqa}{edgevdbheurint8}{32}{pninetyfive}{0.95}
\resdef{mt6855fiqa}{edgevdbheurint8}{64}{recall}{0.998}
\resdef{mt6855fiqa}{edgevdbheurint8}{64}{ms}{1.34}
\resdef{mt6855fiqa}{edgevdbheurint8}{64}{pninetyfive}{1.74}
\resdef{mt6855fiqa}{edgevdbheurint8}{128}{recall}{0.999}
\resdef{mt6855fiqa}{edgevdbheurint8}{128}{ms}{2.40}
\resdef{mt6855fiqa}{edgevdbheurint8}{128}{pninetyfive}{3.09}
\resdef{mt6855fiqa}{edgevdbheurint8}{256}{recall}{1.000}
\resdef{mt6855fiqa}{edgevdbheurint8}{256}{ms}{4.31}
\resdef{mt6855fiqa}{edgevdbheurint8}{256}{pninetyfive}{5.39}
\resdef{mt6855fiqa}{edgevdbsimple}{build}{s}{99}
\resdef{mt6855fiqa}{edgevdbsimple}{16}{recall}{0.889}
\resdef{mt6855fiqa}{edgevdbsimple}{16}{ms}{0.22}
\resdef{mt6855fiqa}{edgevdbsimple}{16}{pninetyfive}{0.34}
\resdef{mt6855fiqa}{edgevdbsimple}{32}{recall}{0.949}
\resdef{mt6855fiqa}{edgevdbsimple}{32}{ms}{0.34}
\resdef{mt6855fiqa}{edgevdbsimple}{32}{pninetyfive}{0.51}
\resdef{mt6855fiqa}{edgevdbsimple}{64}{recall}{0.978}
\resdef{mt6855fiqa}{edgevdbsimple}{64}{ms}{0.58}
\resdef{mt6855fiqa}{edgevdbsimple}{64}{pninetyfive}{0.80}
\resdef{mt6855fiqa}{edgevdbsimple}{128}{recall}{0.990}
\resdef{mt6855fiqa}{edgevdbsimple}{128}{ms}{0.97}
\resdef{mt6855fiqa}{edgevdbsimple}{128}{pninetyfive}{1.33}
\resdef{mt6855fiqa}{edgevdbsimple}{256}{recall}{0.995}
\resdef{mt6855fiqa}{edgevdbsimple}{256}{ms}{1.73}
\resdef{mt6855fiqa}{edgevdbsimple}{256}{pninetyfive}{2.32}
\resdef{mt6855fiqa}{hnswlib}{build}{s}{119}
\resdef{mt6855fiqa}{hnswlib}{16}{recall}{0.899}
\resdef{mt6855fiqa}{hnswlib}{16}{ms}{0.31}
\resdef{mt6855fiqa}{hnswlib}{16}{pninetyfive}{0.43}
\resdef{mt6855fiqa}{hnswlib}{32}{recall}{0.958}
\resdef{mt6855fiqa}{hnswlib}{32}{ms}{0.50}
\resdef{mt6855fiqa}{hnswlib}{32}{pninetyfive}{0.86}
\resdef{mt6855fiqa}{hnswlib}{64}{recall}{0.989}
\resdef{mt6855fiqa}{hnswlib}{64}{ms}{0.84}
\resdef{mt6855fiqa}{hnswlib}{64}{pninetyfive}{1.05}
\resdef{mt6855fiqa}{hnswlib}{128}{recall}{0.996}
\resdef{mt6855fiqa}{hnswlib}{128}{ms}{1.52}
\resdef{mt6855fiqa}{hnswlib}{128}{pninetyfive}{2.00}
\resdef{mt6855fiqa}{hnswlib}{256}{recall}{1.000}
\resdef{mt6855fiqa}{hnswlib}{256}{ms}{2.53}
\resdef{mt6855fiqa}{hnswlib}{256}{pninetyfive}{3.19}
\resdef{mt6855fiqa}{zvec}{build}{s}{86}
\resdef{mt6855fiqa}{zvec}{16}{recall}{0.907}
\resdef{mt6855fiqa}{zvec}{16}{ms}{0.96}
\resdef{mt6855fiqa}{zvec}{16}{pninetyfive}{1.60}
\resdef{mt6855fiqa}{zvec}{32}{recall}{0.965}
\resdef{mt6855fiqa}{zvec}{32}{ms}{1.04}
\resdef{mt6855fiqa}{zvec}{32}{pninetyfive}{1.64}
\resdef{mt6855fiqa}{zvec}{64}{recall}{0.989}
\resdef{mt6855fiqa}{zvec}{64}{ms}{1.30}
\resdef{mt6855fiqa}{zvec}{64}{pninetyfive}{1.93}
\resdef{mt6855fiqa}{zvec}{128}{recall}{0.998}
\resdef{mt6855fiqa}{zvec}{128}{ms}{1.58}
\resdef{mt6855fiqa}{zvec}{128}{pninetyfive}{2.28}
\resdef{mt6855fiqa}{zvec}{256}{recall}{0.999}
\resdef{mt6855fiqa}{zvec}{256}{ms}{2.26}
\resdef{mt6855fiqa}{zvec}{256}{pninetyfive}{2.99}
\resdef{mt6855fiqa}{sqlitevec}{build}{s}{1}
\resdef{mt6855fiqa}{sqlitevec}{scan}{recall}{1.000}
\resdef{mt6855fiqa}{sqlitevec}{scan}{ms}{66.18}
\resdef{mt6855fiqa}{sqlitevec}{scan}{pninetyfive}{70.31}
\resdef{mt6855scifact}{exact}{scan}{recall}{1.000}
\resdef{mt6855scifact}{exact}{scan}{ms}{0.81}
\resdef{mt6855scifact}{exact}{scan}{pninetyfive}{2.89}
\resdef{mt6855scifact}{edgevdbheur}{build}{s}{5}
\resdef{mt6855scifact}{edgevdbheur}{16}{recall}{0.962}
\resdef{mt6855scifact}{edgevdbheur}{16}{ms}{0.16}
\resdef{mt6855scifact}{edgevdbheur}{16}{pninetyfive}{0.25}
\resdef{mt6855scifact}{edgevdbheur}{32}{recall}{0.987}
\resdef{mt6855scifact}{edgevdbheur}{32}{ms}{0.27}
\resdef{mt6855scifact}{edgevdbheur}{32}{pninetyfive}{0.37}
\resdef{mt6855scifact}{edgevdbheur}{64}{recall}{0.996}
\resdef{mt6855scifact}{edgevdbheur}{64}{ms}{0.48}
\resdef{mt6855scifact}{edgevdbheur}{64}{pninetyfive}{0.68}
\resdef{mt6855scifact}{edgevdbheur}{128}{recall}{1.000}
\resdef{mt6855scifact}{edgevdbheur}{128}{ms}{0.79}
\resdef{mt6855scifact}{edgevdbheur}{128}{pninetyfive}{1.07}
\resdef{mt6855scifact}{edgevdbheur}{256}{recall}{1.000}
\resdef{mt6855scifact}{edgevdbheur}{256}{ms}{1.32}
\resdef{mt6855scifact}{edgevdbheur}{256}{pninetyfive}{1.80}
\resdef{mt6855scifact}{edgevdbheurint8}{16}{recall}{0.987}
\resdef{mt6855scifact}{edgevdbheurint8}{16}{ms}{0.27}
\resdef{mt6855scifact}{edgevdbheurint8}{16}{pninetyfive}{0.40}
\resdef{mt6855scifact}{edgevdbheurint8}{32}{recall}{0.996}
\resdef{mt6855scifact}{edgevdbheurint8}{32}{ms}{0.44}
\resdef{mt6855scifact}{edgevdbheurint8}{32}{pninetyfive}{0.59}
\resdef{mt6855scifact}{edgevdbheurint8}{64}{recall}{1.000}
\resdef{mt6855scifact}{edgevdbheurint8}{64}{ms}{0.74}
\resdef{mt6855scifact}{edgevdbheurint8}{64}{pninetyfive}{0.95}
\resdef{mt6855scifact}{edgevdbheurint8}{128}{recall}{1.000}
\resdef{mt6855scifact}{edgevdbheurint8}{128}{ms}{1.31}
\resdef{mt6855scifact}{edgevdbheurint8}{128}{pninetyfive}{2.04}
\resdef{mt6855scifact}{edgevdbheurint8}{256}{recall}{1.000}
\resdef{mt6855scifact}{edgevdbheurint8}{256}{ms}{2.02}
\resdef{mt6855scifact}{edgevdbheurint8}{256}{pninetyfive}{2.42}
\resdef{mt6855scifact}{edgevdbsimple}{build}{s}{5}
\resdef{mt6855scifact}{edgevdbsimple}{16}{recall}{0.930}
\resdef{mt6855scifact}{edgevdbsimple}{16}{ms}{0.14}
\resdef{mt6855scifact}{edgevdbsimple}{16}{pninetyfive}{0.23}
\resdef{mt6855scifact}{edgevdbsimple}{32}{recall}{0.970}
\resdef{mt6855scifact}{edgevdbsimple}{32}{ms}{0.24}
\resdef{mt6855scifact}{edgevdbsimple}{32}{pninetyfive}{0.37}
\resdef{mt6855scifact}{edgevdbsimple}{64}{recall}{0.987}
\resdef{mt6855scifact}{edgevdbsimple}{64}{ms}{0.41}
\resdef{mt6855scifact}{edgevdbsimple}{64}{pninetyfive}{0.59}
\resdef{mt6855scifact}{edgevdbsimple}{128}{recall}{0.994}
\resdef{mt6855scifact}{edgevdbsimple}{128}{ms}{0.68}
\resdef{mt6855scifact}{edgevdbsimple}{128}{pninetyfive}{0.92}
\resdef{mt6855scifact}{edgevdbsimple}{256}{recall}{0.999}
\resdef{mt6855scifact}{edgevdbsimple}{256}{ms}{1.11}
\resdef{mt6855scifact}{edgevdbsimple}{256}{pninetyfive}{1.43}
\resdef{mt6855scifact}{hnswlib}{build}{s}{6}
\resdef{mt6855scifact}{hnswlib}{16}{recall}{0.942}
\resdef{mt6855scifact}{hnswlib}{16}{ms}{0.19}
\resdef{mt6855scifact}{hnswlib}{16}{pninetyfive}{0.26}
\resdef{mt6855scifact}{hnswlib}{32}{recall}{0.980}
\resdef{mt6855scifact}{hnswlib}{32}{ms}{0.31}
\resdef{mt6855scifact}{hnswlib}{32}{pninetyfive}{0.40}
\resdef{mt6855scifact}{hnswlib}{64}{recall}{0.995}
\resdef{mt6855scifact}{hnswlib}{64}{ms}{0.55}
\resdef{mt6855scifact}{hnswlib}{64}{pninetyfive}{0.68}
\resdef{mt6855scifact}{hnswlib}{128}{recall}{0.999}
\resdef{mt6855scifact}{hnswlib}{128}{ms}{0.90}
\resdef{mt6855scifact}{hnswlib}{128}{pninetyfive}{1.23}
\resdef{mt6855scifact}{hnswlib}{256}{recall}{1.000}
\resdef{mt6855scifact}{hnswlib}{256}{ms}{1.42}
\resdef{mt6855scifact}{hnswlib}{256}{pninetyfive}{1.77}
\resdef{mt6855scifact}{zvec}{build}{s}{4}
\resdef{mt6855scifact}{zvec}{16}{recall}{0.943}
\resdef{mt6855scifact}{zvec}{16}{ms}{0.82}
\resdef{mt6855scifact}{zvec}{16}{pninetyfive}{1.53}
\resdef{mt6855scifact}{zvec}{32}{recall}{0.982}
\resdef{mt6855scifact}{zvec}{32}{ms}{0.88}
\resdef{mt6855scifact}{zvec}{32}{pninetyfive}{1.67}
\resdef{mt6855scifact}{zvec}{64}{recall}{0.995}
\resdef{mt6855scifact}{zvec}{64}{ms}{1.07}
\resdef{mt6855scifact}{zvec}{64}{pninetyfive}{1.86}
\resdef{mt6855scifact}{zvec}{128}{recall}{0.998}
\resdef{mt6855scifact}{zvec}{128}{ms}{1.24}
\resdef{mt6855scifact}{zvec}{128}{pninetyfive}{2.28}
\resdef{mt6855scifact}{zvec}{256}{recall}{1.000}
\resdef{mt6855scifact}{zvec}{256}{ms}{1.52}
\resdef{mt6855scifact}{zvec}{256}{pninetyfive}{2.38}
\resdef{mt6855scifact}{sqlitevec}{build}{s}{0}
\resdef{mt6855scifact}{sqlitevec}{scan}{recall}{1.000}
\resdef{mt6855scifact}{sqlitevec}{scan}{ms}{6.10}
\resdef{mt6855scifact}{sqlitevec}{scan}{pninetyfive}{6.68}
\resdef{sm8650fiqa}{hnswlib}{matched}{ms}{1.13}
\resdef{sm8650fiqa}{hnswlib}{matched}{ratio}{2.3}
\resdef{sm8650fiqa}{zvec}{matched}{ms}{1.01}
\resdef{sm8650fiqa}{zvec}{matched}{ratio}{2.1}
\resdef{sm8650fiqa}{exact}{matched}{ratio}{6}
\resdef{sm8650fiqa}{sqlitevec}{matched}{ratio}{88}
\resdef{sm6375fiqa}{hnswlib}{matched}{ms}{1.15}
\resdef{sm6375fiqa}{hnswlib}{matched}{ratio}{1.9}
\resdef{sm6375fiqa}{zvec}{matched}{ms}{1.04}
\resdef{sm6375fiqa}{zvec}{matched}{ratio}{1.7}
\resdef{sm6375fiqa}{exact}{matched}{ratio}{12}
\resdef{sm6375fiqa}{sqlitevec}{matched}{ratio}{97}
\resdef{mt6877fiqa}{hnswlib}{matched}{ms}{1.05}
\resdef{mt6877fiqa}{hnswlib}{matched}{ratio}{1.7}
\resdef{mt6877fiqa}{zvec}{matched}{ms}{1.06}
\resdef{mt6877fiqa}{zvec}{matched}{ratio}{1.8}
\resdef{mt6877fiqa}{exact}{matched}{ratio}{12}
\resdef{mt6877fiqa}{sqlitevec}{matched}{ratio}{107}
\resdef{mt6855fiqa}{hnswlib}{matched}{ms}{1.35}
\resdef{mt6855fiqa}{hnswlib}{matched}{ratio}{1.9}
\resdef{mt6855fiqa}{zvec}{matched}{ms}{1.47}
\resdef{mt6855fiqa}{zvec}{matched}{ratio}{2.0}
\resdef{mt6855fiqa}{exact}{matched}{ratio}{12}
\resdef{mt6855fiqa}{sqlitevec}{matched}{ratio}{92}
\resdef{all}{speedup}{min}{ratio}{1.7}
\resdef{all}{speedup}{max}{ratio}{2.3}
\resdef{all}{edgevdb}{min}{v}{0.48}
\resdef{all}{edgevdb}{max}{v}{0.72}
\resdef{all}{edgevdbmid}{min}{v}{0.61}
\resdef{all}{edgevdbmid}{max}{v}{0.72}
\resdef{all}{edgevdbpninetyfive}{min}{v}{0.65}
\resdef{all}{edgevdbpninetyfive}{max}{v}{0.92}
\resdef{all}{edgevdbnarrow}{min}{v}{0.17}
\resdef{all}{edgevdbnarrow}{max}{v}{0.24}
\resdef{all}{hnswlibmatched}{min}{v}{1.05}
\resdef{all}{hnswlibmatched}{max}{v}{1.35}
\resdef{all}{zvecmatched}{min}{v}{1.01}
\resdef{all}{zvecmatched}{max}{v}{1.47}
\resdef{all}{exactratio}{min}{v}{6}
\resdef{all}{exactratio}{max}{v}{12}
\resdef{all}{exactratiomid}{min}{v}{12}
\resdef{all}{exactratiomid}{max}{v}{12}
\resdef{all}{sqliteratio}{min}{v}{88}
\resdef{all}{sqliteratio}{max}{v}{107}
\resdef{all}{inteightequal}{min}{v}{7}
\resdef{all}{inteightequal}{max}{v}{32}
\resdef{all}{inteightsame}{min}{v}{1.9}
\resdef{all}{inteightsame}{max}{v}{2.3}
\resdef{all}{scanratiosmall}{min}{v}{1.6}
\resdef{all}{scanratiosmall}{max}{v}{1.9}
\resdef{all}{devices}{count}{v}{4}

\resdef{sm8650fiqa}{int8}{64}{slowdown}{2.3}
\resdef{sm8650fiqa}{int8}{equal}{percent}{32}
\resdef{sm6375fiqa}{int8}{64}{slowdown}{1.9}
\resdef{sm6375fiqa}{int8}{equal}{percent}{15}
\resdef{mt6877fiqa}{int8}{64}{slowdown}{2.0}
\resdef{mt6877fiqa}{int8}{equal}{percent}{20}
\resdef{mt6855fiqa}{int8}{64}{slowdown}{1.9}
\resdef{mt6855fiqa}{int8}{equal}{percent}{7}
\resdef{laptopfiqa}{exact}{scan}{recall}{1.000}
\resdef{laptopfiqa}{exact}{scan}{ms}{6.83}
\resdef{laptopfiqa}{sqlitevec}{build}{s}{1}
\resdef{laptopfiqa}{sqlitevec}{scan}{recall}{1.000}
\resdef{laptopfiqa}{sqlitevec}{scan}{ms}{34.26}
\resdef{laptopfiqa}{hnswlib}{build}{s}{38}
\resdef{laptopfiqa}{hnswlib}{16}{recall}{0.899}
\resdef{laptopfiqa}{hnswlib}{16}{ms}{0.09}
\resdef{laptopfiqa}{hnswlib}{32}{recall}{0.960}
\resdef{laptopfiqa}{hnswlib}{32}{ms}{0.14}
\resdef{laptopfiqa}{hnswlib}{64}{recall}{0.988}
\resdef{laptopfiqa}{hnswlib}{64}{ms}{0.25}
\resdef{laptopfiqa}{hnswlib}{128}{recall}{0.996}
\resdef{laptopfiqa}{hnswlib}{128}{ms}{0.43}
\resdef{laptopfiqa}{hnswlib}{256}{recall}{0.999}
\resdef{laptopfiqa}{hnswlib}{256}{ms}{0.78}
\resdef{laptopfiqa}{usearch}{build}{s}{47}
\resdef{laptopfiqa}{usearch}{16}{recall}{0.899}
\resdef{laptopfiqa}{usearch}{16}{ms}{0.13}
\resdef{laptopfiqa}{usearch}{32}{recall}{0.958}
\resdef{laptopfiqa}{usearch}{32}{ms}{0.20}
\resdef{laptopfiqa}{usearch}{64}{recall}{0.988}
\resdef{laptopfiqa}{usearch}{64}{ms}{0.35}
\resdef{laptopfiqa}{usearch}{128}{recall}{0.996}
\resdef{laptopfiqa}{usearch}{128}{ms}{0.63}
\resdef{laptopfiqa}{usearch}{256}{recall}{0.999}
\resdef{laptopfiqa}{usearch}{256}{ms}{1.12}
\resdef{laptopfiqa}{usearchi8}{build}{s}{23}
\resdef{laptopfiqa}{usearchi8}{16}{recall}{0.872}
\resdef{laptopfiqa}{usearchi8}{16}{ms}{0.06}
\resdef{laptopfiqa}{usearchi8}{32}{recall}{0.924}
\resdef{laptopfiqa}{usearchi8}{32}{ms}{0.10}
\resdef{laptopfiqa}{usearchi8}{64}{recall}{0.945}
\resdef{laptopfiqa}{usearchi8}{64}{ms}{0.18}
\resdef{laptopfiqa}{usearchi8}{128}{recall}{0.949}
\resdef{laptopfiqa}{usearchi8}{128}{ms}{0.34}
\resdef{laptopfiqa}{usearchi8}{256}{recall}{0.950}
\resdef{laptopfiqa}{usearchi8}{256}{ms}{0.63}
\resdef{laptopfiqa}{objectbox}{build}{s}{59}
\resdef{laptopfiqa}{objectbox}{16}{recall}{0.900}
\resdef{laptopfiqa}{objectbox}{16}{ms}{0.15}
\resdef{laptopfiqa}{objectbox}{32}{recall}{0.963}
\resdef{laptopfiqa}{objectbox}{32}{ms}{0.23}
\resdef{laptopfiqa}{objectbox}{64}{recall}{0.989}
\resdef{laptopfiqa}{objectbox}{64}{ms}{0.39}
\resdef{laptopfiqa}{objectbox}{128}{recall}{0.998}
\resdef{laptopfiqa}{objectbox}{128}{ms}{0.76}
\resdef{laptopfiqa}{objectbox}{256}{recall}{0.999}
\resdef{laptopfiqa}{objectbox}{256}{ms}{1.43}
\resdef{laptopfiqa}{edgevdbheur}{build}{s}{55}
\resdef{laptopfiqa}{edgevdbheur}{16}{recall}{0.940}
\resdef{laptopfiqa}{edgevdbheur}{16}{ms}{0.12}
\resdef{laptopfiqa}{edgevdbheur}{32}{recall}{0.976}
\resdef{laptopfiqa}{edgevdbheur}{32}{ms}{0.19}
\resdef{laptopfiqa}{edgevdbheur}{64}{recall}{0.994}
\resdef{laptopfiqa}{edgevdbheur}{64}{ms}{0.35}
\resdef{laptopfiqa}{edgevdbheur}{128}{recall}{0.998}
\resdef{laptopfiqa}{edgevdbheur}{128}{ms}{0.61}
\resdef{laptopfiqa}{edgevdbheur}{256}{recall}{0.999}
\resdef{laptopfiqa}{edgevdbheur}{256}{ms}{1.11}
\resdef{laptopfiqa}{edgevdbsimple}{build}{s}{45}
\resdef{laptopfiqa}{edgevdbsimple}{16}{recall}{0.889}
\resdef{laptopfiqa}{edgevdbsimple}{16}{ms}{0.10}
\resdef{laptopfiqa}{edgevdbsimple}{32}{recall}{0.949}
\resdef{laptopfiqa}{edgevdbsimple}{32}{ms}{0.17}
\resdef{laptopfiqa}{edgevdbsimple}{64}{recall}{0.978}
\resdef{laptopfiqa}{edgevdbsimple}{64}{ms}{0.30}
\resdef{laptopfiqa}{edgevdbsimple}{128}{recall}{0.990}
\resdef{laptopfiqa}{edgevdbsimple}{128}{ms}{0.47}
\resdef{laptopfiqa}{edgevdbsimple}{256}{recall}{0.995}
\resdef{laptopfiqa}{edgevdbsimple}{256}{ms}{0.87}

\newcommand{\sys}{EdgeVDB}
\newcommand{\repo}{https://github.com/XformAI/EDGEVDB}

\hypersetup{
  pdftitle={EdgeVDB: A 324 KB Vector Database for Sub-Millisecond On-Device RAG},
  pdfauthor={Jigyansha Jeevan Rout, Amlan Anurag},
  pdfsubject={On-device vector search for retrieval-augmented generation},
  pdfkeywords={on-device RAG, vector database, HNSW, approximate nearest neighbour search, Android, edge AI, retrieval-augmented generation}
}

\title{\sys{}: A 324\,KB Vector Database for\\Sub-Millisecond On-Device RAG}

\author{%
  Jigyansha Jeevan Rout \qquad Amlan Anurag\\[4pt]
  XformAI\\[4pt]
  \texttt{jigyanshajeevan@gmail.com} \qquad \texttt{anuragamlan41@gmail.com}
}

\date{}

\begin{document}

\makeatletter
\twocolumn[{%
\begin{@twocolumnfalse}
\maketitle
\vspace{-2.4em}
\begin{center}
\small Code: \url{\repo} \quad$\cdot$\quad \url{https://www.xformai.in}
\end{center}
\vspace{-0.6em}

\begin{center}
\includegraphics[width=0.84\textwidth]{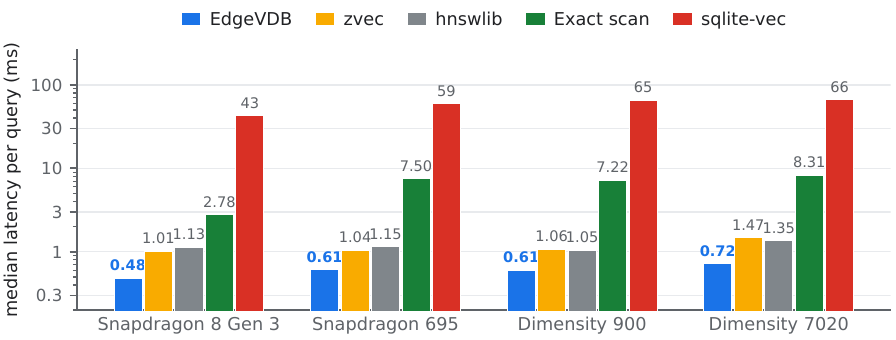}
\captionof{figure}{Median query latency over 57{,}638 real embeddings on four
Android devices (log scale; lower is better). \sys{}, hnswlib and zvec are
compared at 0.994 recall@10; the exhaustive engines are at recall 1.0.}
\label{fig:teaser}
\end{center}
\vspace{-0.4em}

\begin{abstract}
Retrieval-augmented generation is moving onto phones and other edge devices,
where the retrieval layer must fit in a small binary, run without a server,
and perform well on mobile processors. We present \sys{}, an open-source
embedded vector database written in C++17 with a single C interface used by
Kotlin, Swift and Python bindings. Around an HNSW index it packages lexical
(BM25) and structural ranking signals, a rule-based entity graph, an object
and relation store, and device-to-device replication, in a 324\,KB library.

We evaluate the index on real sentence embeddings on four Android devices
with processors from two vendors: a flagship (Snapdragon 8 Gen 3) and three
mid-range chips (Snapdragon 695, Dimensity 900 and Dimensity 7020). On all
four, \sys{} is the fastest engine we tested at high recall. Over 57{,}638
vectors it reaches \res{sm8650fiqa}{edgevdbheur}{64}{recall} recall@10
at a median of \res{sm8650fiqa}{edgevdbheur}{64}{ms}\,ms per query on
the flagship and \res{all}{edgevdbmid}{min}{v} to \res{all}{edgevdbmid}{max}{v}\,ms on the
mid-range devices, which is \res{all}{speedup}{min}{ratio} to \res{all}{speedup}{max}{ratio} times
faster than hnswlib and zvec at the same recall, 6 to 12 times faster than an
exhaustive scan, and roughly two orders of magnitude faster than sqlite-vec.

Two things make this possible, and both are contributions of this paper.
First, we document and quantify a pitfall in HNSW construction that mature
libraries avoid but that is easy to introduce: when over-full neighbour lists
are trimmed by distance alone, the long-range links kept by diversity-based
selection are lost, and on tightly clustered data recall plateaus regardless
of search effort. Second, we describe a low-memory incremental way to keep
neighbour lists diverse, which costs one byte per node and brings build time
back to that of distance-only trimming. We close with design lessons
from building for mobile processors, including why quantised (int8) graph
traversal does not yet pay off there and what it needs in order to.
\end{abstract}

\vspace{1.4em}
\end{@twocolumnfalse}
}]
\makeatother

\section{Introduction}

Retrieval-augmented generation (RAG) grounds a language model's output in
retrieved text \citep{lewis2020rag}. The usual deployment keeps the vector
index on a server. A growing set of applications cannot: assistants that must
work offline, tools that handle documents which may not leave the device, and
embedded systems with no reliable network. For these, embedding, indexing and
retrieval all run locally, next to an on-device language model that already
takes most of the memory and most of the application's size budget.

On-device vector search is not new. ObjectBox \citep{objectbox}, sqlite-vec
\citep{sqlitevec}, USearch \citep{usearch} and zvec \citep{zvec} all run on
phones, and MicroNN \citep{pound2025micronn}, MobileRAG
\citep{park2025mobilerag} and EdgeRAG \citep{seemakhupt2024edgerag} study the
problem in the research literature. \sys{} occupies a specific point in this
space: a small library that bundles the
pieces a RAG application needs around the vector index (lexical and
structural ranking, an entity graph, an object store, replication) behind one
C interface, so that one binary serves Android, iOS and desktop.

This paper shows that the small library is also a fast one. We built a
benchmark that runs inside an Android app, ran it on four devices against
the embedded engines an Android developer would otherwise choose, and found
\sys{} ahead of all of them at high recall on every device
(Figure~\ref{fig:teaser}, Section~\ref{sec:results}). The result rests on
how the graph is built. Evaluating on real embeddings led us to a subtle
pitfall in maintaining HNSW neighbour lists, and to an inexpensive,
low-memory scheme that avoids it (Section~\ref{sec:index}). We also share
what the measurements taught us about quantised traversal and search-time
tuning on mobile processors (Section~\ref{sec:lessons}).

\paragraph{Contributions.}
\begin{enumerate}
  \item \textbf{A fast, compact on-device index.} On four Android devices
        and 57{,}638 real embeddings, \sys{} reaches 0.994 recall@10 in
        \res{all}{edgevdb}{min}{v} to \res{all}{edgevdb}{max}{v}\,ms,
        \res{all}{speedup}{min}{ratio}--\res{all}{speedup}{max}{ratio}$\times$
        faster than hnswlib and zvec at equal recall
        (Section~\ref{sec:results}).
  \item \textbf{An HNSW construction pitfall, quantified, and a low-memory
        fix.} Trimming neighbour lists by distance discards the links that
        diversity selection kept; we measure the cost on real embeddings and
        describe an incremental link-maintenance scheme that avoids it at
        one byte per node with no change to the file format
        (Section~\ref{sec:index}).
  \item \textbf{A system description} of \sys{} and its design constraints
        (Section~\ref{sec:system}).
  \item \textbf{An on-device benchmark} that runs unchanged on desktop and
        inside an Android app, released with the raw results
        (Sections~\ref{sec:method} and~\ref{sec:repro}).
  \item \textbf{Design lessons} for on-device indexes, including what
        quantised traversal needs before it pays off on mobile processors
        (Section~\ref{sec:lessons}).
\end{enumerate}

\section{Background and Related Work}

\paragraph{Graph indexes.} HNSW \citep{malkov2020hnsw} builds a layered
proximity graph and answers queries with a beam search of width $ef$. Its
neighbour-selection heuristic (Algorithm~4 in the original paper) keeps a
candidate only if it is closer to the new node than to every neighbour already
kept, which spreads links across directions instead of packing them into the
nearest cluster; an option, \emph{keepPrunedConnections}, back-fills unused
slots with the closest pruned candidates. hnswlib \citep{hnswlib}, Faiss
\citep{douze2024faiss} and USearch \citep{usearch} are widely used
implementations. They differ in how they keep a neighbour list within its
capacity when a new reverse link arrives: hnswlib, Faiss and USearch re-run
diversity selection over the whole list, while Apache Lucene
\citep{lucene} evicts the least diverse neighbour incrementally
(Section~\ref{sec:index}). Traversing on quantised vectors and re-ranking
with full precision is standard practice
\citep{subramanya2019diskann,douze2024faiss}.

\paragraph{Adaptive search effort.} Several methods vary search effort per
query: learned early termination \citep{li2020laet}, distribution-aware
selection of $ef$ \citep{zhang2025adaef}, recall-targeted termination
\citep{chatzakis2025darth}, distance-based stopping rules with guarantees
\citep{aljazzazi2025adaptivebeam}, and patience-based termination
\citep{teofili2025patience}. Section~\ref{sec:lessons} reports our
experience with a simple rule in this family.

\paragraph{On-device vector search and RAG.} MicroNN
\citep{pound2025micronn} is a disk-resident, updatable index designed for
constrained devices. MobileRAG \citep{park2025mobilerag} and EdgeRAG
\citep{seemakhupt2024edgerag} reduce memory by keeping parts of the index on
flash or regenerating embeddings on demand; LEANN \citep{wang2025leann}
recomputes embeddings at query time to shrink storage. MUSE
\citep{zhao2025muse} argues that graph indexes suit mobile systems-on-chip
poorly and designs an inverted-file index for them. These systems target
corpora that do not fit in memory. \sys{} takes the opposite position for a
smaller envelope: tens of thousands of chunks held in memory, which covers
personal document collections and which Section~\ref{sec:results} shows a
graph index searches in about half a millisecond on current phones.

\paragraph{Embedded stores.} ObjectBox \citep{objectbox} combines an object
database, an HNSW index and a commercial sync service. sqlite-vec
\citep{sqlitevec} adds exhaustive vector search to SQLite. zvec \citep{zvec}
is an embedded database with dense, sparse and full-text search and an
Android SDK. USearch \citep{usearch} is a compact graph index with mobile
bindings. CozoDB \citep{cozodb} and VelesDB \citep{velesdb} combine graph
queries with vector search. To our knowledge none of these combines hybrid
ranking, an entity graph used as a ranking signal, an object and relation
store, replication and native mobile bindings in one permissively licensed
library; each covers a subset.

\paragraph{Graph-augmented retrieval.} GraphRAG \citep{edge2024graphrag},
LightRAG \citep{guo2024lightrag} and HippoRAG \citep{gutierrez2024hipporag}
build entity graphs with a language model. Lighter approaches avoid the model
at indexing time \citep{wang2025sprig}, and SmartRAG
\citep{jiang2026smartrag} brings graph-based retrieval to phones with a
learned entity recogniser. \sys{}'s entity graph is rule-based; it is
described below and evaluated in future work.

\section{System Overview}
\label{sec:system}

\begin{figure*}[t]
\centering
\resizebox{0.86\textwidth}{!}{
\begin{tikzpicture}[
    font={\scriptsize\hyphenpenalty=10000 \exhyphenpenalty=10000 },
    box/.style={draw=black!70, rounded corners=2pt, align=center, inner sep=3pt,
                minimum height=0.86cm, fill=white},
    bind/.style={box, fill=blue!6, minimum width=3.45cm},
    api/.style={box, fill=blue!14, minimum width=15cm, minimum height=0.72cm},
    stage/.style={box, fill=orange!10, text width=1.9cm, minimum height=1.12cm},
    store/.style={box, fill=green!9, text width=1.86cm, minimum height=1.3cm},
    hot/.style={store, fill=red!16, draw=red!70!black, line width=0.9pt},
    svc/.style={box, fill=gray!10, minimum height=1.0cm},
    file/.style={draw=black!55, fill=white, font=\ttfamily\tiny, inner sep=2.2pt},
    lane/.style={font=\scriptsize\bfseries, anchor=east, text=black!75},
    flow/.style={-{Stealth[length=4.5pt]}, black!70, line width=0.55pt},
    layer/.style={-{Stealth[length=6pt]}, black!55, line width=1.3pt},
    both/.style={{Stealth[length=4.5pt]}-{Stealth[length=4.5pt]}, black!70, line width=0.55pt},
  ]

  \node[bind] (kt)  at (1.725,10.55) {\textbf{Kotlin}\\Android, JNI};
  \node[bind] (sw)  at (5.575,10.55) {\textbf{Swift}\\iOS, bridging header};
  \node[bind] (py)  at (9.425,10.55) {\textbf{Python}\\ctypes};
  \node[bind] (cc)  at (13.275,10.55) {\textbf{C / C++}\\direct linkage};

  \node[api] (capi) at (7.5,9.25) {\textbf{C interface} (\texttt{vectordb.h}): opaque handles,
      append-only configuration struct, one ABI for every binding};
  \foreach \b in {kt,sw,py,cc} \draw[flow] (\b.south) -- (\b.south |- capi.north);

  \node[lane] at (1.28,7.55) {Query};
  \node[stage] (q1) at (2.65,7.55)  {Embed query\\(or own vector)};
  \node[stage] (q2) at (5.05,7.55)  {Candidates:\\HNSW $\cup$ BM25};
  \node[stage] (q3) at (7.45,7.55)  {Relational\\filter};
  \node[stage] (q4) at (9.85,7.55)  {Rank: dense,\\keyword, page;\\sum or RRF};
  \node[stage] (q5) at (12.25,7.55) {Entity-graph\\expansion};
  \node[stage, text width=1.2cm] (q6) at (14.3,7.55) {Token\\budget};
  \foreach \a/\b in {q1/q2,q2/q3,q3/q4,q4/q5,q5/q6} \draw[flow] (\a) -- (\b);

  \node[lane] at (1.28,6.15) {Ingest};
  \node[stage] (i1) at (2.65,6.15)  {Chunk: text,\\doc, page};
  \node[stage] (i2) at (5.05,6.15)  {Embed chunk\\(or own vector)};
  \node[stage] (i3) at (7.45,6.15)  {Store chunk};
  \node[stage] (i4) at (9.85,6.15)  {Index: HNSW,\\BM25, page};
  \node[stage] (i5) at (12.25,6.15) {Extract\\entities};
  \node[stage, text width=1.2cm] (i6) at (14.3,6.15) {Stamp\\clock};
  \foreach \a/\b in {i1/i2,i2/i3,i3/i4,i4/i5,i5/i6} \draw[flow] (\a) -- (\b);

  \begin{scope}[on background layer]
    \node[draw=black!55, rounded corners=3pt, fill=orange!3, inner sep=5pt,
          fit=(q1)(q6)(i1)(i6), inner xsep=7pt,
          label={[font=\scriptsize\bfseries, anchor=south west, inner sep=1.5pt]north west:Query engine}] (eng) {};
  \end{scope}
  \draw[layer] (capi.south) -- (capi.south |- eng.north);

  \node[store] (cs)  at (1.02,3.95)  {\textbf{Chunk store}\\text, vector,\\doc, page};
  \node[hot]   (hn)  at (3.18,3.95)  {\textbf{HNSW index}\\float32,\\in memory};
  \node[store] (lx)  at (5.34,3.95)  {\textbf{Lexical index}\\BM25, rebuilt\\on open};
  \node[store] (pg)  at (7.50,3.95)  {\textbf{Page index}\\chunk $\rightarrow$\\doc, page};
  \node[store] (kg)  at (9.66,3.95)  {\textbf{Entity graph}\\rule-based\\extraction};
  \node[store] (ob)  at (11.82,3.95) {\textbf{Object store}\\schema-less\\records};
  \node[store] (rl)  at (13.98,3.95) {\textbf{Relation index}\\typed,\\directed edges};

  \begin{scope}[on background layer]
    \node[draw=black!55, rounded corners=3pt, fill=green!3, inner sep=5pt,
          fit=(cs)(rl), inner xsep=7pt,
          label={[font=\scriptsize\bfseries, anchor=south west, inner sep=1.5pt]north west:Stores and indexes}] (st) {};
  \end{scope}
  \draw[layer] (eng.south) -- (eng.south |- st.north);

  \node[svc, text width=3.9cm] (emb) at (2.2,2.05)
      {\textbf{Embedder} (optional)\\WordPiece + ONNX Runtime,\\loaded at run time};
  \node[svc, text width=5.4cm] (per) at (7.5,2.05)
      {\textbf{Persistence}\\write to temporary file, then rename;\\CRC-32 trailer; bounds-checked loaders};
  \node[svc, text width=3.7cm] (syn) at (12.9,2.05)
      {\textbf{Replication}\\last-writer-wins deltas,\\logical clocks, tombstones};

  \draw[layer] (st.south -| per.north) -- (per.north);
  \draw[flow] (emb.west) -- (-0.75,2.05) -- (-0.75,6.85) -- (eng.west |- 0,6.85);

  \node[file] (f1) at (4.35,0.55) {chunks.bin};
  \node[file, right=2pt of f1] (f2) {hnsw.bin};
  \node[file, right=2pt of f2] (f3) {page.bin};
  \node[file, right=2pt of f3] (f4) {kg.bin};
  \node[file, right=2pt of f4] (f5) {objects.bin};
  \node[file, right=2pt of f5] (f6) {relations.bin};
  \begin{scope}[on background layer]
    \node[draw=black!55, dashed, rounded corners=2pt, inner sep=4pt, fit=(f1)(f6),
          label={[font=\tiny, anchor=north west, inner sep=1pt]south west:storage directory}] (dir) {};
  \end{scope}
  \draw[layer] (per.south) -- (per.south |- dir.north);

  \node[box, dashed, fill=white, text width=2.3cm, minimum height=0.6cm] (peer) at (12.9,0.55) {other device};
  \draw[both] (syn.south) -- node[right, font=\tiny] {delta} (peer.north);
  \draw[flow] (syn.north) -- (syn.north |- st.south);

  \node[hot, minimum height=0.3cm, text width=0.32cm, inner sep=0pt] (lg) at (0.33,0.55) {};
  \node[anchor=west, font=\tiny, align=left] at (0.58,0.55) {evaluated in\\this paper};
\end{tikzpicture}
}
\caption{Architecture of \sys{}. Every language binding calls one C
interface. The query engine runs the query and ingest paths over a set of
in-memory stores and indexes, which a common persistence layer writes to six
files; replication exchanges deltas with other devices. The HNSW index
(highlighted) is the component evaluated in this paper.}
\label{fig:arch}
\end{figure*}
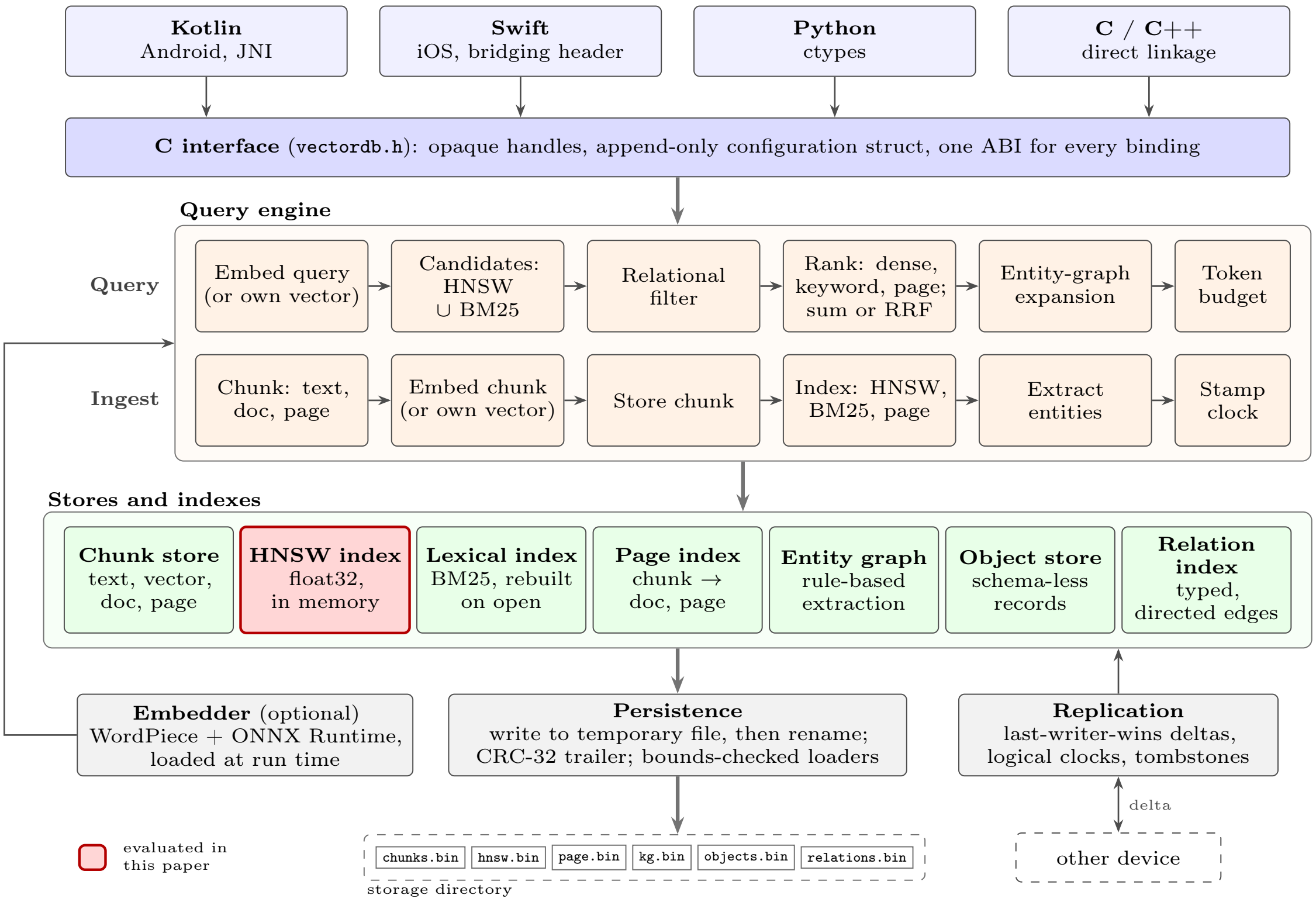

\sys{} is a C++17 library of roughly six thousand lines with no required
dependencies. A C interface with opaque handles is the only public surface;
the Kotlin (JNI), Swift and Python (ctypes) bindings all call it and take
their defaults from it. As packaged for Android (arm64) in our build, the
shared library is 324\,KB; for scale, the zvec library used in
Section~\ref{sec:results} is 32.9\,MB, about a hundred times larger.
Figure~\ref{fig:arch} shows the structure.

\paragraph{Data model.} The unit of storage is a chunk: up to 512 bytes of
text, a 384-dimensional L2-normalised embedding, a document identifier and a
page number. Embeddings come from a MiniLM sentence encoder
\citep{reimers2019sbert} run through ONNX Runtime, which the core loads
dynamically when present; callers may instead supply their own vectors.

\paragraph{Components.}
\begin{itemize}
  \item \textbf{Vector index.} An in-memory HNSW graph over float32 vectors
        with a NEON distance kernel on arm64 and SSE2 on x86, tombstoned
        deletes and automatic compaction (Section~\ref{sec:index}).
  \item \textbf{Lexical index.} An in-memory BM25 \citep{robertson2009bm25}
        inverted index; in hybrid mode lexical and vector candidates are
        unioned before ranking.
  \item \textbf{Ranker.} Combines dense similarity, a keyword-overlap score
        and a page-proximity score, either as a weighted sum or by reciprocal
        rank fusion \citep{cormack2009rrf}. Page proximity rewards chunks
        near the best-scoring chunk of the same document, a positional prior
        in the tradition of \citet{lv2009plm}.
  \item \textbf{Entity graph.} Rule-based extraction of capitalised and
        domain terms at insert time, used for one-hop context expansion and
        as an optional additional list in rank fusion.
  \item \textbf{Object and relation store.} Schema-less records with typed
        edges, usable as a filter on retrieval.
  \item \textbf{Replication.} Last-writer-wins delta exchange with logical
        clocks, device-partitioned identifiers and delete tombstones, in the
        style of state-based replicated data types \citep{shapiro2011crdt}.
  \item \textbf{Persistence.} Each store is written to a temporary file and
        renamed into place, with a CRC-32 trailer checked on load; a corrupt
        index file is rebuilt from the chunk store.
\end{itemize}

\paragraph{Scope of this paper.} The vector index is the component every
query passes through, and it is what we evaluate here. The ranker, the entity
graph and replication are implemented and tested for correctness; measuring
their effect on retrieval quality needs different datasets and is the subject
of a follow-up paper (Section~\ref{sec:future}).

\section{The Graph Index}
\label{sec:index}

\sys{}'s index follows HNSW with $M=16$ links per node on upper layers,
$M_0=32$ on the base layer, and $ef_{\text{construction}}=200$. New nodes
select neighbours with the diversity heuristic and back-fill unused slots
(\emph{keepPrunedConnections}), so base-layer lists are full from the moment
a node is inserted. Full lists are a deliberate choice: they give higher
recall at a given beam width, which is what lets \sys{} reach a target recall
with a narrower beam than the other engines in Section~\ref{sec:results}.

\subsection{A pitfall: trimming by distance alone}

Inserting a node adds a reverse link to each of its neighbours. A neighbour
whose list is already full must drop one link. The natural way to do this,
found in textbook presentations and used by early versions of \sys{}, keeps
the $M_0$ closest. This undoes the diversity heuristic: the links it had kept precisely
because they point somewhere different are the far ones, and they are the
first to be dropped. Because lists are always full, this happens on almost
every insert.

Mature implementations avoid this. hnswlib, Faiss and USearch apply
diversity selection whenever a list overflows, and Lucene evicts the least
diverse neighbour. The original algorithm description, however, allows
either selection rule when shrinking a list, and an implementation that
applies the heuristic to new nodes only looks correct and passes tests on
easy data. We quantify what it costs.

\begin{figure*}[t]
\centering
\includegraphics[width=0.62\textwidth]{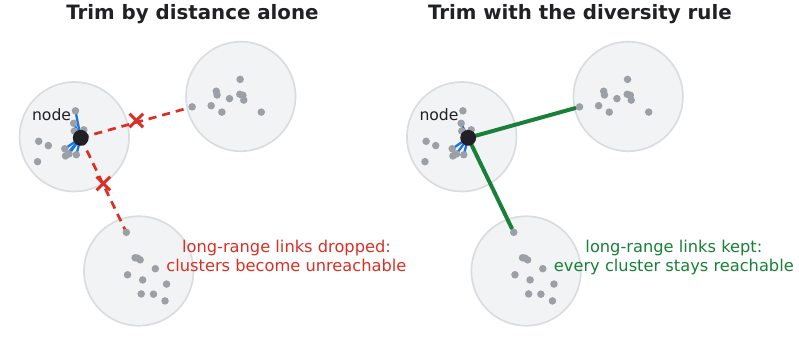}
\caption{The trimming pitfall, schematically. A node in a dense cluster has
a full neighbour list. Keeping only its closest links (left) drops the few
long-range links that connect it to other clusters; applying the diversity
rule when trimming (right) keeps them.}
\label{fig:pitfall}
\end{figure*}

Figure~\ref{fig:pitfall} illustrates the consequence. The effect depends on
the data. On 2{,}000 synthetic vectors in 20 tight
clusters, recall@5 was 0.70 and did not change as $ef$ grew from 32 to 128,
with either selection policy for new nodes: whole clusters had become
unreachable from the entry point. With the diversity policy also applied when
trimming, recall is 1.00. On real embeddings, which are less sharply
clustered, the effect is lower recall at a given search effort instead of a
hard cap (Table~\ref{tab:ablation}): on FiQA, recall@10 at $ef=16$ rises from 0.911
to 0.940.

\subsection{Incremental link maintenance}

The direct fix, used by hnswlib, Faiss and USearch, re-runs neighbour
selection over the $M_0+1$ candidates each time a list overflows. This is
correct, but with full lists it is expensive: we measured about
6{,}300 distance computations per insert spent on re-selection, against
about 2{,}200 for the insertion search itself, and build time rose by roughly
two thirds.

We exploit the layout that selection with back-fill already produces: a list
is the diverse links in order of distance to the owner, followed by the
back-filled links in the same order. Storing the number of diverse links, one
byte per node for the base layer, lets one new link be placed without
re-deriving the rest:
\begin{enumerate}
  \item The new link is tested only against diverse links that are closer to
        the owner than it is. If one of them is closer to the new link than
        the owner is, the new link is pruned.
  \item A pruned link competes only with the back-filled links: it replaces
        the farthest of them if it is closer, and is otherwise discarded.
  \item A kept link joins the diverse set. Diverse links farther from the
        owner are re-tested against it alone, and any it now dominates are
        demoted to the back-filled part. One link is then dropped: the
        farthest back-filled link, or the farthest diverse link if there are
        none.
\end{enumerate}
Distances from the owner to its existing links are not stored; they are
computed on demand, and a pruned link is placed among the back-filled links
by binary search. The count is not persisted: after loading, a list
recomputes it with one full selection the first time it overflows, so the
on-disk format is unchanged.

\begin{figure*}[t]
\centering
\includegraphics[width=0.78\textwidth]{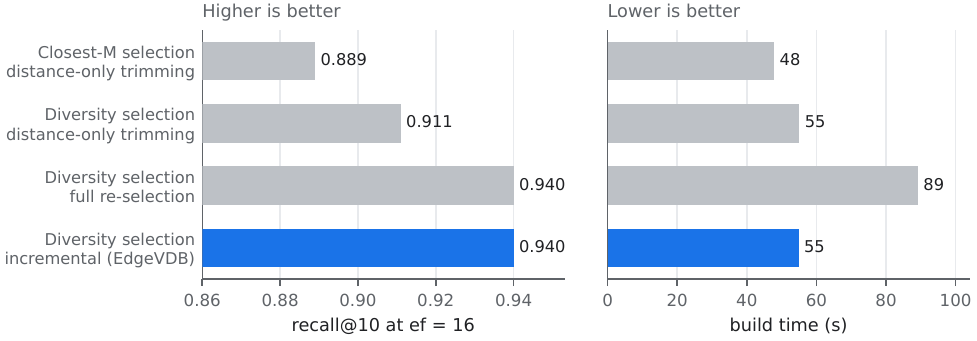}
\caption{Effect of link maintenance on FiQA (57{,}638 vectors, laptop).
Applying the diversity rule when trimming raises recall at a narrow beam
(left); doing it incrementally removes the build-time cost of full
re-selection (right).}
\label{fig:ablation}
\end{figure*}

The scheme is not identical to full re-selection. When a diverse link is
demoted, links it had previously pruned are not re-examined. Empirically the
difference is within noise (Figure~\ref{fig:ablation},
Table~\ref{tab:ablation}): recall matches full
re-selection, and build time returns to that of distance-only trimming.

\paragraph{Relation to Lucene.} Apache Lucene's HNSW builder
\citep{lucene} is the closest existing design. It keeps each neighbour list
sorted together with a stored score per link and, on overflow, evicts the
most distant neighbour that fails the diversity test, checking established
entries only against newly added ones. Our scheme follows the same
incremental idea with a different trade-off, chosen for memory-constrained
devices: it stores one byte per node instead of a score per link (128 bytes
per node at $M_0=32$), recomputing the few owner distances it needs on
demand, and it keeps an explicit split between diverse and back-filled
links so that lists stay full.

\begin{table*}[t]
\centering
\small
\caption{Link maintenance on FiQA (57{,}638 vectors, laptop), recall@10 at
three beam widths. The last row is \sys{}'s configuration. Build times
come from separate single runs and vary by a few seconds between runs.}
\label{tab:ablation}
\begin{tabular}{@{}p{7.4cm}rrrr@{}}
\toprule
Variant & Build (s) & $ef{=}16$ & $ef{=}64$ & $ef{=}256$ \\
\midrule
Closest-M selection; distance-only trimming & 48 & 0.889 & 0.978 & 0.995 \\
Diversity selection; distance-only trimming & 55 & 0.911 & 0.985 & 0.997 \\
Diversity selection; full re-selection on overflow & 89 & 0.940 & 0.994 & 0.999 \\
Diversity selection; incremental link maintenance (EdgeVDB) & 55 & 0.940 & 0.994 & 0.999 \\

\bottomrule
\end{tabular}
\end{table*}

\paragraph{Other changes.} Vectors are stored in separate allocations, so
each distance computation in the search loop began with a cache miss;
prefetching the vectors of a node's unvisited neighbours before computing
distances reduced query time by about a fifth. Diversity selection is now
the default policy.

\section{Evaluation Method}
\label{sec:method}

\paragraph{Data.} We use two BEIR corpora \citep{thakur2021beir}: SciFact
(5{,}183 documents) and FiQA-2018 (57{,}638 documents). Each document (title
and text, truncated to 256 tokens) and each query is embedded with
all-MiniLM-L6-v2 \citep{reimers2019sbert}, mean-pooled and L2-normalised,
giving 384-dimensional vectors. The first 500 queries of each set are used.
Queries are never part of the indexed set.

\paragraph{Metric.} Ground truth is the exact top 10 by inner product,
computed on the device under test. We report recall@10 against it and the
median per-query latency; 95th-percentile latency is in the released result
files. Each query is timed individually on a single thread, after 20 warm-up
queries, and every query set is run three times.

\paragraph{Engines.} All graph indexes use $M=16$,
$ef_{\text{construction}}=200$ and inner product, and are swept over
$ef \in \{16, 32, 64, 128, 256\}$.
\begin{itemize}
  \item \textbf{\sys{}} with its default configuration; a closest-$M$
        variant is reported as an ablation, and the experimental int8
        traversal mode in Section~\ref{sec:lessons}.
  \item \textbf{hnswlib} \citep{hnswlib}, compiled from source with the same
        compiler and flags as \sys{}.
  \item \textbf{zvec} 0.8.1 \citep{zvec}, through its C interface, using its
        official Android package, configured with one query thread and one
        optimisation thread to match the single-threaded engines. Build time
        includes its flush and optimise steps.
  \item \textbf{sqlite-vec} 0.1.9 \citep{sqlitevec} with SQLite 3.50.4, an
        exhaustive scan through a virtual table, in an in-memory database.
  \item \textbf{Exact scan}: a loop over all vectors using \sys{}'s distance
        kernel, as the no-index baseline.
  \item \textbf{USearch} 2.26.6 \citep{usearch} and \textbf{ObjectBox}
        \citep{objectbox} are included in a laptop cross-check
        (Section~\ref{sec:laptop}); we did not run them on the devices.
\end{itemize}

\paragraph{Harness.} One header implements dataset loading, ground truth,
building and timing for every engine. The \sys{} Android demo app runs it on
the device through JNI, from a benchmark screen or an \texttt{adb} command,
and records device model, core frequencies, battery temperature and the
system thermal status around each stage. A command-line program runs the same
header on desktop. \sys{}, hnswlib and sqlite-vec are compiled into one
benchmark library with NDK~25 (Clang~14) at \texttt{-O3} for arm64; zvec is
linked from its prebuilt Android library.

\begin{table*}[t]
\centering
\small
\caption{Devices. Core frequencies are the maxima reported by the kernel.}
\label{tab:devices}
\resizebox{\textwidth}{!}{%
\begin{tabular}{@{}lllll@{}}
\toprule
Device & Processor & Cores (max GHz) & RAM & Android \\
\midrule
OnePlus CPH2691 & Qualcomm SM8650 (Snapdragon 8 Gen 3) & 1$\times$3.3, 5$\times$3.0--3.1, 2$\times$2.3 & 11\,GB & 17 \\
Samsung SM-X210 & Qualcomm SM6375 (Snapdragon 695) & 2$\times$2.2, 6$\times$1.8 & 7.4\,GB & 16 \\
OnePlus IV2201 & MediaTek MT6877 (Dimensity 900) & 2$\times$2.4, 6$\times$2.0 & 7.5\,GB & 13 \\
Motorola moto g54 5G & MediaTek MT6855 (Dimensity 7020) & 2$\times$2.2, 6$\times$2.0 & 11.6\,GB & 15 \\
\bottomrule
\end{tabular}}
\end{table*}

\paragraph{Devices.} Table~\ref{tab:devices} lists the four devices: one
flagship and three mid-range, two with Qualcomm processors and two with
MediaTek. Each was connected over USB and charging during its run. The system
thermal status stayed at its lowest level on all four; battery temperature
stayed within 1.1\,\textdegree{}C on three of the devices and rose from 31.0
to 35.6\,\textdegree{}C on the Dimensity 900 device.

\section{Results}
\label{sec:results}

\subsection{\sys{} is the fastest engine at high recall on all four devices}

\begin{table*}[t]
\centering
\small
\caption{Median query latency (ms) at matched recall on FiQA (57{,}638
vectors). The target is the recall \sys{} reaches at $ef=64$; the latency of
hnswlib and zvec at that recall is interpolated linearly between their two
adjacent beam widths, and the ratio is relative to \sys{}. Exact scan and
sqlite-vec are exhaustive (recall 1.0). The lowest latency on each device is
in bold.}
\label{tab:matched}
\begin{tabular}{@{}lrrrrrrrr@{}}
\toprule
 & & \sys{} & \multicolumn{2}{c}{hnswlib} & \multicolumn{2}{c}{zvec} & Exact & sqlite- \\
\cmidrule(lr){4-5}\cmidrule(lr){6-7}
Device & recall@10 & ms & ms & ratio & ms & ratio & scan & vec \\
\midrule
Snapdragon 8 Gen 3 & 0.994 & \textbf{0.48} & 1.13 & 2.3$\times$ & 1.01 & 2.1$\times$ & 2.78 & 42.6 \\
Snapdragon 695 & 0.994 & \textbf{0.61} & 1.15 & 1.9$\times$ & 1.04 & 1.7$\times$ & 7.50 & 59.5 \\
Dimensity 900 & 0.994 & \textbf{0.61} & 1.05 & 1.7$\times$ & 1.06 & 1.8$\times$ & 7.22 & 65.1 \\
Dimensity 7020 & 0.994 & \textbf{0.72} & 1.35 & 1.9$\times$ & 1.47 & 2.0$\times$ & 8.31 & 66.2 \\

\bottomrule
\end{tabular}
\end{table*}

Table~\ref{tab:matched} is the main result. At
\res{sm8650fiqa}{edgevdbheur}{64}{recall} recall@10 over 57{,}638
vectors, \sys{} answers a query in a median of
\res{sm8650fiqa}{edgevdbheur}{64}{ms}\,ms on the Snapdragon 8 Gen 3 and
\res{all}{edgevdbmid}{min}{v} to \res{all}{edgevdbmid}{max}{v}\,ms on the three mid-range
chips. For the same recall hnswlib needs \res{all}{hnswlibmatched}{min}{v} to
\res{all}{hnswlibmatched}{max}{v}\,ms across the four devices, and zvec
\res{all}{zvecmatched}{min}{v} to \res{all}{zvecmatched}{max}{v}\,ms. \sys{} is therefore
\res{all}{speedup}{min}{ratio} to \res{all}{speedup}{max}{ratio} times
faster than either on every device. Against the engines that do not build an
index, it is \res{all}{exactratio}{min}{v} to \res{all}{exactratio}{max}{v} times faster
than a plain exhaustive scan and \res{all}{sqliteratio}{min}{v} to
\res{all}{sqliteratio}{max}{v} times faster than sqlite-vec.

\begin{table*}[t]
\centering
\small
\caption{FiQA (57{,}638 vectors) on four devices: recall@10 and median
latency in ms at three beam widths, and build time from a single run. The
highest recall at each beam width is in bold.}
\label{tab:devicesfiqa}
\begin{tabular}{@{}lrrrrrrr@{}}
\toprule
 & \multicolumn{2}{c}{$ef{=}16$} & \multicolumn{2}{c}{$ef{=}64$} & \multicolumn{2}{c}{$ef{=}128$} & Build \\
\cmidrule(lr){2-3}\cmidrule(lr){4-5}\cmidrule(lr){6-7}
Engine & recall & ms & recall & ms & recall & ms & (s) \\
\midrule
\multicolumn{8}{@{}l}{\textbf{Snapdragon 8 Gen 3}} \\
EdgeVDB & \textbf{0.940} & 0.17 & \textbf{0.994} & 0.48 & \textbf{0.998} & 0.66 & 70 \\
hnswlib & 0.899 & 0.26 & 0.989 & 0.72 & 0.996 & 1.27 & 153 \\
zvec & 0.903 & 0.35 & 0.990 & 0.96 & \textbf{0.998} & 1.05 & 52 \\
EdgeVDB, closest-$M$ & 0.889 & 0.15 & 0.978 & 0.38 & 0.990 & 0.67 & 59 \\
Exact scan & \multicolumn{6}{l}{recall 1.000, 2.78 ms (exhaustive)} & none \\
sqlite-vec & \multicolumn{6}{l}{recall 1.000, 42.64 ms (exhaustive)} & 0.7 \\
\addlinespace[4pt]
\multicolumn{8}{@{}l}{\textbf{Snapdragon 695}} \\
EdgeVDB & \textbf{0.940} & 0.22 & \textbf{0.994} & 0.61 & \textbf{0.998} & 1.06 & 104 \\
hnswlib & 0.899 & 0.27 & 0.989 & 0.73 & 0.996 & 1.28 & 110 \\
zvec & 0.906 & 0.53 & 0.989 & 0.81 & 0.997 & 1.18 & 81 \\
EdgeVDB, closest-$M$ & 0.889 & 0.19 & 0.978 & 0.49 & 0.990 & 0.89 & 89 \\
Exact scan & \multicolumn{6}{l}{recall 1.000, 7.50 ms (exhaustive)} & none \\
sqlite-vec & \multicolumn{6}{l}{recall 1.000, 59.45 ms (exhaustive)} & 0.8 \\
\addlinespace[4pt]
\multicolumn{8}{@{}l}{\textbf{Dimensity 900}} \\
EdgeVDB & \textbf{0.940} & 0.22 & \textbf{0.994} & 0.61 & \textbf{0.998} & 1.05 & 105 \\
hnswlib & 0.899 & 0.26 & 0.989 & 0.67 & 0.996 & 1.17 & 108 \\
zvec & 0.905 & 0.49 & 0.990 & 0.87 & \textbf{0.998} & 1.21 & 77 \\
EdgeVDB, closest-$M$ & 0.889 & 0.18 & 0.978 & 0.50 & 0.990 & 0.87 & 87 \\
Exact scan & \multicolumn{6}{l}{recall 1.000, 7.22 ms (exhaustive)} & none \\
sqlite-vec & \multicolumn{6}{l}{recall 1.000, 65.10 ms (exhaustive)} & 0.7 \\
\addlinespace[4pt]
\multicolumn{8}{@{}l}{\textbf{Dimensity 7020}} \\
EdgeVDB & \textbf{0.940} & 0.24 & \textbf{0.994} & 0.72 & \textbf{0.998} & 1.17 & 117 \\
hnswlib & 0.899 & 0.31 & 0.989 & 0.84 & 0.996 & 1.52 & 119 \\
zvec & 0.907 & 0.96 & 0.989 & 1.30 & \textbf{0.998} & 1.58 & 86 \\
EdgeVDB, closest-$M$ & 0.889 & 0.22 & 0.978 & 0.58 & 0.990 & 0.97 & 99 \\
Exact scan & \multicolumn{6}{l}{recall 1.000, 8.31 ms (exhaustive)} & none \\
sqlite-vec & \multicolumn{6}{l}{recall 1.000, 66.18 ms (exhaustive)} & 0.9 \\

\bottomrule
\end{tabular}
\end{table*}

\begin{figure*}[t]
\centering
\includegraphics[width=\textwidth]{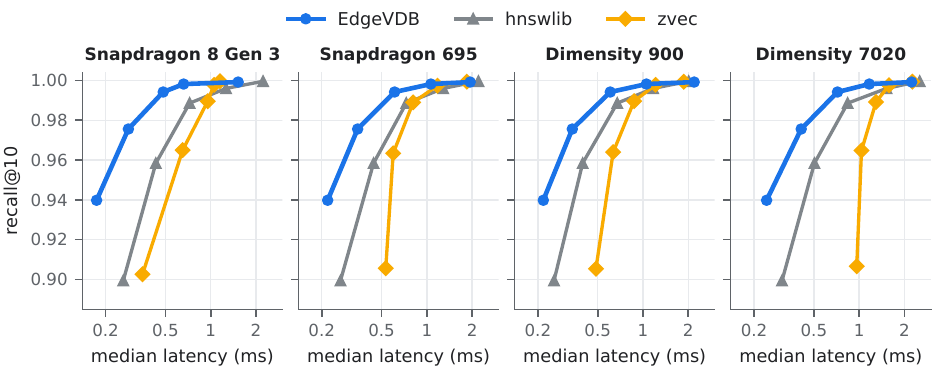}
\caption{Recall@10 against median query latency on FiQA (57{,}638 vectors),
one point per beam width from 16 to 256. Up and to the left is better. \sys{}
is ahead of both other graph engines up to 0.998 recall on every device.}
\label{fig:curves}
\end{figure*}

Table~\ref{tab:devicesfiqa} and Figure~\ref{fig:curves} give the full
picture. \sys{} leads across the operating range that matters for retrieval.
At the narrowest beam it already reaches
\res{sm8650fiqa}{edgevdbheur}{16}{recall} recall, where hnswlib reaches
\res{sm8650fiqa}{hnswlib}{16}{recall} and zvec
\res{sm8650fiqa}{zvec}{16}{recall}, and it does so in
\res{all}{edgevdbnarrow}{min}{v} to \res{all}{edgevdbnarrow}{max}{v}\,ms. Its
95th-percentile latency at $ef=64$ is between
\res{all}{edgevdbpninetyfive}{min}{v} and \res{all}{edgevdbpninetyfive}{max}{v}\,ms across
the four devices, so the tail stays under a millisecond.

Three observations support the result.
\begin{itemize}
  \item \textbf{It is consistent.} The ordering of the engines is the same
        on a flagship and on three mid-range chips from two vendors, and the
        mid-range devices agree closely with each other
        (\res{all}{edgevdbmid}{min}{v} to \res{all}{edgevdbmid}{max}{v}\,ms at $ef=64$).
  \item \textbf{It is the same index everywhere.} \sys{}'s recall is
        identical on all four devices to four decimal places, and matches
        the laptop: the graph does not depend on the platform.
  \item \textbf{Diversity-preserving construction is what wins.} The
        closest-$M$ ablation (fourth row of each block) needs a much wider
        beam for the same recall: it reaches
        \res{sm8650fiqa}{edgevdbsimple}{64}{recall} at $ef=64$, where the
        default configuration reaches
        \res{sm8650fiqa}{edgevdbheur}{64}{recall}.
\end{itemize}

\paragraph{Where the advantage comes from.} Two things combine. The denser,
diversity-preserving graph of Section~\ref{sec:index} reaches a given recall
with a narrower beam, and \sys{} ships a hand-written NEON distance kernel.
hnswlib has hand-written kernels for x86 only and relies on the compiler on
arm64, so on these devices part of \sys{}'s margin over hnswlib is low-level
tuning for the target platform. We regard that tuning as part of what an
on-device library must provide; Section~\ref{sec:laptop} separates the two
effects on x86, where both libraries are tuned.

\paragraph{Other operating points.} \sys{} is tuned for the range where
retrieval for RAG operates, up to about 0.998 recall. At the very widest beam
($ef=256$, recall above 0.999) zvec is level with \sys{} on one device and
slightly ahead on the other three (\res{sm8650fiqa}{zvec}{256}{ms} against
\res{sm8650fiqa}{edgevdbheur}{256}{ms}\,ms on the flagship,
\res{mt6855fiqa}{zvec}{256}{ms} against
\res{mt6855fiqa}{edgevdbheur}{256}{ms}\,ms on the Dimensity 7020), and zvec
builds
its index somewhat faster (\res{sm6375fiqa}{zvec}{build}{s} against
\res{sm6375fiqa}{edgevdbheur}{build}{s}\,s on the Snapdragon 695). We ran
zvec with a single query thread to match the other engines. Build times on
the flagship varied between runs, so we report them for completeness and
base our conclusions on query latency and recall, which were stable.

\subsection{Small collections}

\begin{table*}[t]
\centering
\small
\caption{SciFact (5{,}183 vectors): graph indexes at $ef=64$ against
exhaustive search. Recall@10 and median latency in ms; the lowest latency on
each device is in bold.}
\label{tab:small}
\setlength{\tabcolsep}{4.5pt}
\begin{tabular}{@{}l\devcolspec@{}}
\toprule
 & \multicolumn{2}{c}{Snapdragon 8 Gen 3} & \multicolumn{2}{c}{Snapdragon 695} & \multicolumn{2}{c}{Dimensity 900} & \multicolumn{2}{c}{Dimensity 7020} \\
\cmidrule(lr){2-3}\cmidrule(lr){4-5}\cmidrule(lr){6-7}\cmidrule(lr){8-9}
Engine & recall & ms & recall & ms & recall & ms & recall & ms \\

\midrule
Exact scan & 1.000 & 0.16 & 1.000 & 0.63 & 1.000 & 0.69 & 1.000 & 0.81 \\
\midrule
EdgeVDB & 0.996 & \textbf{0.08} & 0.996 & \textbf{0.39} & 0.996 & \textbf{0.37} & 0.996 & \textbf{0.48} \\
hnswlib & 0.995 & 0.38 & 0.995 & 0.47 & 0.995 & 0.46 & 0.995 & 0.55 \\
zvec & 0.994 & 0.99 & 0.994 & 0.61 & 0.994 & 1.65 & 0.995 & 1.07 \\
sqlite-vec & 1.000 & 3.93 & 1.000 & 5.78 & 1.000 & 6.30 & 1.000 & 6.10 \\

\bottomrule
\end{tabular}
\end{table*}

\begin{figure}[t]
\centering
\includegraphics[width=\columnwidth]{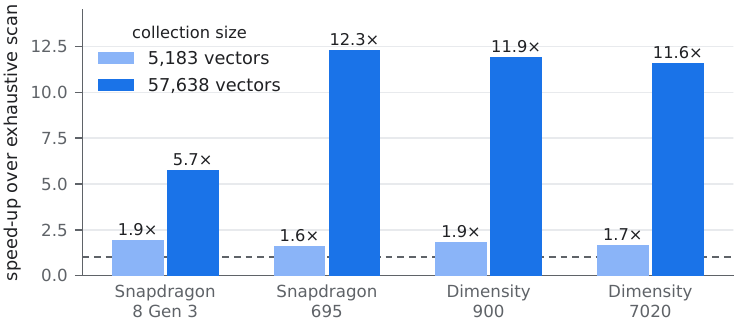}
\caption{How much faster \sys{} (at $ef=64$) is than an exhaustive scan, by
collection size. The dashed line marks parity with the scan. The index pays
off at 5{,}183 vectors and its advantage grows with collection size and on
slower processors.}
\label{fig:scale}
\end{figure}

Personal collections are often a few thousand chunks, where exhaustive search
is a credible alternative to any index. Table~\ref{tab:small} shows that
\sys{} is the fastest engine at this size too, and the only one that beats a
plain scan on every device: \res{sm8650scifact}{edgevdbheur}{64}{ms}\,ms
against \res{sm8650scifact}{exact}{scan}{ms}\,ms on the flagship, and
\res{sm6375scifact}{edgevdbheur}{64}{ms} against
\res{sm6375scifact}{exact}{scan}{ms}\,ms on the Snapdragon 695. On the
flagship, whose scan is very fast, hnswlib and zvec are slower than brute
force at 5{,}183 vectors. The index's advantage over a scan grows with
collection size and on slower processors (Figure~\ref{fig:scale}): at 57{,}638 vectors it is
\res{sm8650fiqa}{exact}{matched}{ratio} times on the flagship and about
\res{all}{exactratiomid}{max}{v} times on the mid-range devices, against
\res{all}{scanratiosmall}{min}{v} to \res{all}{scanratiosmall}{max}{v} times at 5{,}183
vectors.

\subsection{Laptop cross-check}
\label{sec:laptop}

\begin{table}[t]
\centering
\footnotesize
\setlength{\tabcolsep}{2.6pt}
\caption{FiQA (57{,}638 vectors) on a laptop (Intel Core i5-8265U, GCC~15.2,
\texttt{-O3}): recall@10 and \emph{mean} latency in ms, and build time.
\sys{} rows and the other rows come from separate runs on the same machine.
USearch was measured through its official package in one batched call.
$^\dagger$ObjectBox is measured through its Python binding, one call per
query. The highest recall at each beam width is in bold.}
\label{tab:laptop}
\begin{tabular}{@{}lrrrrrrr@{}}
\toprule
 & \multicolumn{2}{c}{$ef{=}16$} & \multicolumn{2}{c}{$ef{=}64$} & \multicolumn{2}{c}{$ef{=}256$} & Build \\
\cmidrule(lr){2-3}\cmidrule(lr){4-5}\cmidrule(lr){6-7}
Engine & recall & ms & recall & ms & recall & ms & (s) \\
\midrule
EdgeVDB & \textbf{0.940} & 0.12 & \textbf{0.994} & 0.35 & \textbf{0.999} & 1.11 & 55 \\
hnswlib & 0.899 & 0.09 & 0.988 & 0.25 & \textbf{0.999} & 0.78 & 38 \\
USearch f32 & 0.899 & 0.13 & 0.988 & 0.35 & \textbf{0.999} & 1.12 & 47 \\
USearch int8 & 0.872 & 0.06 & 0.945 & 0.18 & 0.950 & 0.63 & 23 \\
ObjectBox$^\dagger$ & 0.900 & 0.15 & 0.989 & 0.39 & \textbf{0.999} & 1.43 & 59 \\
\midrule
Exact scan & \multicolumn{6}{l}{recall 1.000, 6.83 ms (exhaustive)} & none \\
sqlite-vec & \multicolumn{6}{l}{recall 1.000, 34.26 ms (exhaustive)} & 0.7 \\

\bottomrule
\end{tabular}
\end{table}

A laptop is not \sys{}'s target, but it lets us compare against two engines
we did not run on the devices, and it removes the SIMD asymmetry with
hnswlib: here both use hand-written SSE kernels
(Table~\ref{tab:laptop}). At a fixed beam width \sys{} again has the highest
recall of the graph indexes. At equal recall it is level with hnswlib
(\res{laptopfiqa}{edgevdbheur}{64}{recall} in
\res{laptopfiqa}{edgevdbheur}{64}{ms}\,ms, against
\res{laptopfiqa}{hnswlib}{64}{recall} in
\res{laptopfiqa}{hnswlib}{64}{ms}\,ms and
\res{laptopfiqa}{hnswlib}{128}{recall} in
\res{laptopfiqa}{hnswlib}{128}{ms}\,ms for hnswlib) and ahead of USearch in
float32 and of ObjectBox at high recall. So on x86, where every library is
tuned, the graph design alone brings \sys{} to parity with the reference
implementation; on arm64 the NEON kernel turns parity into a clear lead.
USearch with int8 storage is faster at every beam width but, without
re-ranking, its recall saturates near
\res{laptopfiqa}{usearchi8}{256}{recall}. These laptop figures were collected
in separate runs with an earlier version of the harness that recorded mean
latency only, so they support the qualitative conclusion, not fine
comparisons.

\section{Design Lessons}
\label{sec:lessons}

Building and measuring an index on phones taught us several things that we
expect to apply to other on-device engines. We share them here together with
the data behind them.

\subsection{Quantised traversal needs a vectorised kernel to pay off}

\begin{figure*}[t]
\centering
\includegraphics[width=\textwidth]{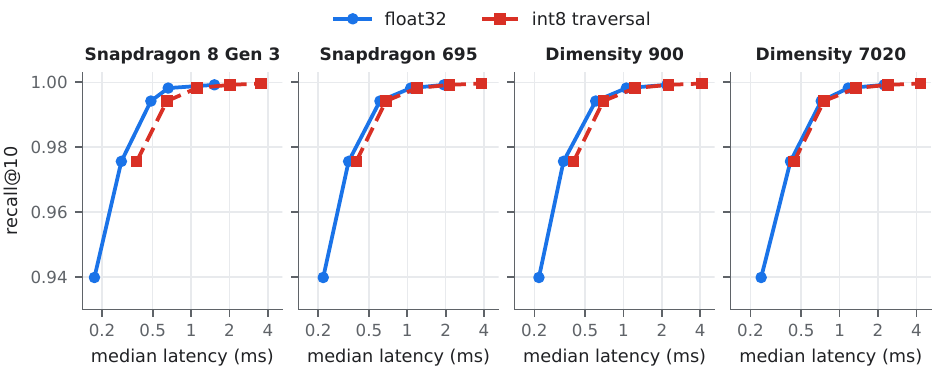}
\caption{\sys{}'s experimental int8 traversal mode against its default
float32 search on FiQA. With a scalar int8 kernel, float32 remains the better
choice on all four devices.}
\label{fig:int8}
\end{figure*}

\begin{table*}[t]
\centering
\small
\caption{\sys{}'s experimental int8 traversal mode against its default
float32 search at the same nominal beam width on FiQA: recall@10 and median
latency in ms. The int8 mode internally doubles the beam and re-ranks with
float32.}
\label{tab:int8}
\begin{tabular}{@{}lrrrrrrrr@{}}
\toprule
 & \multicolumn{4}{c}{$ef{=}16$} & \multicolumn{4}{c}{$ef{=}64$} \\
\cmidrule(lr){2-5}\cmidrule(lr){6-9}
 & \multicolumn{2}{c}{float32} & \multicolumn{2}{c}{int8} & \multicolumn{2}{c}{float32} & \multicolumn{2}{c}{int8} \\
Device & recall & ms & recall & ms & recall & ms & recall & ms \\
\midrule
Snapdragon 8 Gen 3 & 0.940 & 0.17 & 0.976 & 0.37 & 0.994 & 0.48 & 0.998 & 1.11 \\
Snapdragon 695 & 0.940 & 0.22 & 0.976 & 0.40 & 0.994 & 0.61 & 0.998 & 1.19 \\
Dimensity 900 & 0.940 & 0.22 & 0.976 & 0.41 & 0.994 & 0.61 & 0.998 & 1.23 \\
Dimensity 7020 & 0.940 & 0.24 & 0.976 & 0.44 & 0.994 & 0.72 & 0.998 & 1.34 \\

\bottomrule
\end{tabular}
\end{table*}

Traversing the graph on int8-quantised vectors and re-ranking the survivors
with full precision is a well-established way to cut distance cost
\citep{subramanya2019diskann,douze2024faiss}. \sys{} includes an experimental
mode of this kind, which widens the beam to absorb quantisation noise and
re-ranks with float32. We measured it on all four devices to decide whether
it should become the default. It should not yet
(Figure~\ref{fig:int8}, Table~\ref{tab:int8}): at equal recall, float32
search is faster on every device. For example, both reach
\res{sm8650fiqa}{edgevdbheur}{32}{recall} recall at
\res{sm8650fiqa}{edgevdbheur}{32}{ms}\,ms (float32) and
\res{sm8650fiqa}{edgevdbheurint8}{16}{ms}\,ms (int8) on the flagship, and
across the four devices the int8 mode takes \res{all}{inteightequal}{min}{v}\% to
\res{all}{inteightequal}{max}{v}\% longer for the same recall. At the same nominal
beam width it is \res{all}{inteightsame}{min}{v} to \res{all}{inteightsame}{max}{v} times
slower, because the mode searches a doubled beam.

The measurements point to exactly what the mode needs.
\begin{itemize}
  \item \textbf{A vectorised int8 kernel.} \sys{}'s float32 distance kernel
        is hand-written NEON, while the int8 kernel is portable scalar code.
        On these processors a well-tuned float32 kernel beats an untuned
        integer one, so quantisation alone buys nothing.
  \item \textbf{A beam matched to the quantisation error.} Doubling the beam
        is a conservative choice; the recall figures in Table~\ref{tab:int8}
        show it is more than is needed.
  \item \textbf{Quantised-only storage.} The mode keeps float32 vectors for
        re-ranking. Its real prize on a phone is memory, which requires
        storing the quantised vectors alone or keeping the originals on
        flash.
\end{itemize}
The int8 results of USearch on x86 (Table~\ref{tab:laptop}) show what a tuned
implementation gains in speed. Until \sys{} has the three items above,
float32 search is the default and the recommended configuration, and it is
the one behind every result in Section~\ref{sec:results}.

\subsection{Beam width is the control that matters}

We experimented with a rule that widens the search only for queries that look
hard, re-running the base-layer search with a doubled beam when the first and
$k$-th results are nearly equidistant. On our data its recall equalled that
of plain search at the wider beam, at a slightly higher cost because the
first pass is repeated. A single well-chosen beam width was the better
setting, and it is what \sys{} uses by default. Per-query adaptivity remains
a promising direction when the decision is learned or made during the search
\citep{li2020laet,zhang2025adaef,chatzakis2025darth}, and \sys{}'s per-query
beam parameter leaves room for it.

\subsection{Measure on real embeddings with held-out queries}

Synthetic vectors mislead in both directions. Uniform random
high-dimensional vectors are far harder to index than real sentence
embeddings and understate what a graph index achieves, while tightly
clustered synthetic data exposes connectivity problems that real data only
hints at (Section~\ref{sec:index}). Queries drawn from the indexed set
overstate recall, because each query's nearest neighbour is itself. Every
result in this paper therefore uses real embeddings and queries that are not
in the index. The same reasoning shapes \sys{}'s open-time self-check, which
runs a short benchmark when a database is opened to confirm that the index
behaves correctly on the device: we are extending it to sample the user's own
vectors, so that it validates recall on the data that matters.

\section{Future Work}
\label{sec:future}

\paragraph{Evaluating the full system.} A follow-up paper will evaluate the
components that distinguish \sys{} from a bare index: the page-proximity
signal on corpora with page-level evidence labels; the entity graph on
multi-hop question answering, against lexical retrieval alone; and
replication, including how search results differ across replicas whose rows
have converged but whose graphs were built in different orders.

\paragraph{Broader measurement.} The results here come from one measurement
session per device on two corpora of up to 57{,}638 vectors. We plan to
extend the benchmark in four directions: repeated runs, to report confidence
intervals; energy and memory per engine, which needs each engine in its own
process and devices running on battery; pinning the benchmark thread to a
performance core, so that each device's best case is measured; and larger
collections, updates and deletes, and more embedding models. We also plan to
run USearch and ObjectBox on the devices, and zvec with its default thread
settings.

\paragraph{The index and the bindings.} On the index itself we plan a
vectorised int8 kernel with quantised-only storage, a contiguous vector
layout, and an automatic choice between exhaustive search and the graph by
collection size. Because every binding is a thin layer over the one C
interface, adding languages is inexpensive; a React Native binding is planned
next, to reach applications built with cross-platform frameworks.

\section{Availability and Reproducibility}
\label{sec:repro}

\sys{} is open source under the Apache~2.0 licence.
\begin{itemize}
  \item \textbf{Source code:} \url{\repo}
  \item \textbf{Documentation:} \url{https://xformai.github.io/EDGEVDB/}
  \item \textbf{Python package:} \url{https://pypi.org/project/edgevdb/}
  \item \textbf{Issue tracker:} \url{\repo/issues}
\end{itemize}
This paper describes version 0.3.0 (tag \texttt{v0.3.0}), which contains
the index changes of Section~\ref{sec:index}. Everything needed to repeat the
measurements is in the repository as well:
\begin{itemize}
  \item the benchmark core, \texttt{tests/benchmarks/device\_bench.hpp}, and
        its command-line front end;
  \item the Android benchmark screen in the demo app
        (\texttt{android/demos/rag-demo});
  \item scripts in \texttt{tools/device\_bench/} that produce the embedding
        files from the BEIR corpora, copy them to a device and retrieve the
        results.
\end{itemize}
Third-party engines are enabled by pointing the build at local copies of
their sources or packages; nothing is downloaded at build time. The raw
result files behind every table and figure in this paper, with the device
and thermal readings recorded during each run, and the script that generates
the tables from them, are released with the paper.

\section{Conclusion}

\sys{} packages the retrieval side of on-device RAG, a vector index with
lexical and structural ranking, an entity graph, an object store and
replication, in a 324\,KB library behind one C interface. On four Android
devices spanning a flagship and three mid-range processors from two vendors,
its index is the fastest engine we tested at high recall: it answers queries
over 57{,}638 real embeddings at 0.994 recall@10 in \res{all}{edgevdb}{min}{v} to
\res{all}{edgevdb}{max}{v}\,ms,
\res{all}{speedup}{min}{ratio} to \res{all}{speedup}{max}{ratio} times
faster than hnswlib and zvec at the same recall and far ahead of exhaustive
search. The result rests on avoiding a neighbour-trimming pitfall that
removes an HNSW graph's long-range links, and on an
inexpensive way to keep neighbour lists diverse as the graph grows. The same
measurements showed that, on mobile processors, quantised traversal needs a
vectorised kernel and quantised-only storage before it beats a well-tuned
float32 search. With the index established, the components that distinguish
\sys{} from a bare index are the subject of our next paper.

{\small

}


\begin{thebibliography}{33}
\providecommand{\natexlab}[1]{#1}
\providecommand{\url}[1]{\texttt{#1}}
\expandafter\ifx\csname urlstyle\endcsname\relax
  \providecommand{\doi}[1]{doi: #1}\else
  \providecommand{\doi}{doi: \begingroup \urlstyle{rm}\Url}\fi

\bibitem[Al-Jazzazi et~al.(2025)Al-Jazzazi, Diwan, Gou, Musco, Musco, and Suel]{aljazzazi2025adaptivebeam}
Yousef Al-Jazzazi, Haya Diwan, Jinrui Gou, Cameron Musco, Christopher Musco, and Torsten Suel.
\newblock Distance adaptive beam search for provably accurate graph-based nearest neighbor search.
\newblock In \emph{Advances in Neural Information Processing Systems}, volume~38, pages 110958--110987, 2025.
\newblock URL \url{https://arxiv.org/abs/2505.15636}.

\bibitem[{Alibaba}(2026)]{zvec}
{Alibaba}.
\newblock zvec: An embedded vector database.
\newblock Software, version 0.8.1, 2026.
\newblock URL \url{https://github.com/alibaba/zvec}.

\bibitem[{Apache Software Foundation}(2026)]{lucene}
{Apache Software Foundation}.
\newblock {Apache Lucene}: {HNSW} graph builder (\texttt{HnswGraphBuilder}, \texttt{NeighborArray}).
\newblock Software, source read November 2026, 2026.
\newblock URL \url{https://github.com/apache/lucene/tree/main/lucene/core/src/java/org/apache/lucene/util/hnsw}.

\bibitem[Chatzakis et~al.(2025)Chatzakis, Papakonstantinou, and Palpanas]{chatzakis2025darth}
Manos Chatzakis, Yannis Papakonstantinou, and Themis Palpanas.
\newblock {DARTH}: Declarative recall through early termination for approximate nearest neighbor search.
\newblock \emph{Proceedings of the ACM on Management of Data}, 3\penalty0 (4):\penalty0 1--26, 2025.
\newblock URL \url{https://doi.org/10.1145/3749160}.

\bibitem[Cormack et~al.(2009)Cormack, Clarke, and B{\"u}ttcher]{cormack2009rrf}
Gordon~V. Cormack, Charles L.~A. Clarke, and Stefan B{\"u}ttcher.
\newblock Reciprocal rank fusion outperforms {Condorcet} and individual rank learning methods.
\newblock In \emph{Proceedings of the 32nd International ACM SIGIR Conference on Research and Development in Information Retrieval}, pages 758--759, 2009.
\newblock URL \url{https://doi.org/10.1145/1571941.1572114}.

\bibitem[{CozoDB contributors}(2026)]{cozodb}
{CozoDB contributors}.
\newblock {CozoDB}: A transactional, relational-graph-vector database.
\newblock Software, 2026.
\newblock URL \url{https://github.com/cozodb/cozo}.

\bibitem[Douze et~al.(2026)Douze, Guzhva, Deng, Johnson, Szilvasy, Mazar{\'e}, Lomeli, Hosseini, and J{\'e}gou]{douze2024faiss}
Matthijs Douze, Alexandr Guzhva, Chengqi Deng, Jeff Johnson, Gergely Szilvasy, Pierre-Emmanuel Mazar{\'e}, Maria Lomeli, Lucas Hosseini, and Herv{\'e} J{\'e}gou.
\newblock The {Faiss} library.
\newblock \emph{IEEE Transactions on Big Data}, 12\penalty0 (2):\penalty0 346--361, 2026.
\newblock URL \url{https://doi.org/10.1109/TBDATA.2025.3618474}.

\bibitem[Edge et~al.(2024)Edge, Trinh, Cheng, Bradley, Chao, Mody, Truitt, Metropolitansky, Ness, and Larson]{edge2024graphrag}
Darren Edge, Ha~Trinh, Newman Cheng, Joshua Bradley, Alex Chao, Apurva Mody, Steven Truitt, Dasha Metropolitansky, Robert~Osazuwa Ness, and Jonathan Larson.
\newblock From local to global: A graph {RAG} approach to query-focused summarization.
\newblock arXiv preprint arXiv:2404.16130, 2024.
\newblock URL \url{https://arxiv.org/abs/2404.16130}.

\bibitem[Garcia(2026)]{sqlitevec}
Alex Garcia.
\newblock sqlite-vec: A vector search {SQLite} extension.
\newblock Software, version 0.1.9, 2026.
\newblock URL \url{https://github.com/asg017/sqlite-vec}.

\bibitem[Guo et~al.(2025)Guo, Xia, Yu, Ao, and Huang]{guo2024lightrag}
Zirui Guo, Lianghao Xia, Yanhua Yu, Tu~Ao, and Chao Huang.
\newblock {LightRAG}: Simple and fast retrieval-augmented generation.
\newblock In \emph{Findings of the Association for Computational Linguistics: EMNLP 2025}, pages 10746--10761, 2025.
\newblock URL \url{https://doi.org/10.18653/v1/2025.findings-emnlp.568}.

\bibitem[Guti{\'e}rrez et~al.(2024)Guti{\'e}rrez, Shu, Gu, Yasunaga, and Su]{gutierrez2024hipporag}
Bernal~Jim{\'e}nez Guti{\'e}rrez, Yiheng Shu, Yu~Gu, Michihiro Yasunaga, and Yu~Su.
\newblock {HippoRAG}: Neurobiologically inspired long-term memory for large language models.
\newblock In \emph{Advances in Neural Information Processing Systems}, volume~37, pages 59532--59569, 2024.
\newblock URL \url{https://arxiv.org/abs/2405.14831}.

\bibitem[{hnswlib contributors}(2026)]{hnswlib}
{hnswlib contributors}.
\newblock hnswlib: Header-only {C++/Python} library for fast approximate nearest neighbors.
\newblock Software, commit \texttt{ca42672}, 2026.
\newblock URL \url{https://github.com/nmslib/hnswlib}.

\bibitem[{Jayaram Subramanya} et~al.(2019){Jayaram Subramanya}, Devvrit, Simhadri, Krishnaswamy, and Kadekodi]{subramanya2019diskann}
Suhas {Jayaram Subramanya}, Fnu Devvrit, Harsha~Vardhan Simhadri, Ravishankar Krishnaswamy, and Rohan Kadekodi.
\newblock {DiskANN}: Fast accurate billion-point nearest neighbor search on a single node.
\newblock In \emph{Advances in Neural Information Processing Systems}, volume~32, pages 13748--13758, 2019.
\newblock URL \url{https://proceedings.neurips.cc/paper/2019/hash/09853c7fb1d3f8ee67a61b6bf4a7f8e6-Abstract.html}.

\bibitem[Jiang et~al.(2026)Jiang, Li, Liu, Li, Zhou, Wang, Deng, Wang, and Dai]{jiang2026smartrag}
Zhihan Jiang, Meng Li, Shenghao Liu, Keran Li, Ruiben Zhou, Wei Wang, Xianjun Deng, Shuai Wang, and Haipeng Dai.
\newblock {SmartRAG}: Native graph-based {RAG} for mobile device.
\newblock arXiv preprint arXiv:2607.14661, 2026.
\newblock URL \url{https://arxiv.org/abs/2607.14661}.

\bibitem[Lewis et~al.(2020)Lewis, Perez, Piktus, Petroni, Karpukhin, Goyal, K{\"u}ttler, Lewis, Yih, Rockt{\"a}schel, Riedel, and Kiela]{lewis2020rag}
Patrick Lewis, Ethan Perez, Aleksandra Piktus, Fabio Petroni, Vladimir Karpukhin, Naman Goyal, Heinrich K{\"u}ttler, Mike Lewis, Wen-tau Yih, Tim Rockt{\"a}schel, Sebastian Riedel, and Douwe Kiela.
\newblock Retrieval-augmented generation for knowledge-intensive {NLP} tasks.
\newblock In \emph{Advances in Neural Information Processing Systems}, volume~33, pages 9459--9474, 2020.
\newblock URL \url{https://arxiv.org/abs/2005.11401}.

\bibitem[Li et~al.(2020)Li, Zhang, Andersen, and He]{li2020laet}
Conglong Li, Minjia Zhang, David~G. Andersen, and Yuxiong He.
\newblock Improving approximate nearest neighbor search through learned adaptive early termination.
\newblock In \emph{Proceedings of the 2020 ACM SIGMOD International Conference on Management of Data}, pages 2539--2554, 2020.
\newblock URL \url{https://doi.org/10.1145/3318464.3380600}.

\bibitem[Lv and Zhai(2009)]{lv2009plm}
Yuanhua Lv and ChengXiang Zhai.
\newblock Positional language models for information retrieval.
\newblock In \emph{Proceedings of the 32nd International ACM SIGIR Conference on Research and Development in Information Retrieval}, pages 299--306, 2009.
\newblock URL \url{https://doi.org/10.1145/1571941.1571994}.

\bibitem[Malkov and Yashunin(2020)]{malkov2020hnsw}
Yu.~A. Malkov and D.~A. Yashunin.
\newblock Efficient and robust approximate nearest neighbor search using hierarchical navigable small world graphs.
\newblock \emph{IEEE Transactions on Pattern Analysis and Machine Intelligence}, 42\penalty0 (4):\penalty0 824--836, 2020.
\newblock URL \url{https://doi.org/10.1109/TPAMI.2018.2889473}.

\bibitem[{ObjectBox Ltd.}(2026)]{objectbox}
{ObjectBox Ltd.}
\newblock {ObjectBox}: On-device vector search.
\newblock Software and documentation, Python binding 5.0.0, 2026.
\newblock URL \url{https://docs.objectbox.io/on-device-vector-search}.

\bibitem[Park et~al.(2025)Park, Lee, and Kim]{park2025mobilerag}
Taehwan Park, Geonho Lee, and Min-Soo Kim.
\newblock {MobileRAG}: A fast, memory-efficient, and energy-efficient method for on-device {RAG}.
\newblock arXiv preprint arXiv:2507.01079, 2025.
\newblock URL \url{https://arxiv.org/abs/2507.01079}.

\bibitem[Pound et~al.(2025)Pound, Chabert, Bhushan, Goswami, Pacaci, and Chowdhury]{pound2025micronn}
Jeffrey Pound, Floris Chabert, Arjun Bhushan, Ankur Goswami, Anil Pacaci, and Shihabur~Rahman Chowdhury.
\newblock {MicroNN}: An on-device disk-resident updatable vector database.
\newblock In \emph{Companion of the 2025 International Conference on Management of Data (SIGMOD/PODS '25)}, pages 608--621, 2025.
\newblock URL \url{https://doi.org/10.1145/3722212.3724444}.

\bibitem[Reimers and Gurevych(2019)]{reimers2019sbert}
Nils Reimers and Iryna Gurevych.
\newblock Sentence-{BERT}: Sentence embeddings using {Siamese} {BERT}-networks.
\newblock In \emph{Proceedings of the 2019 Conference on Empirical Methods in Natural Language Processing and the 9th International Joint Conference on Natural Language Processing (EMNLP-IJCNLP)}, pages 3980--3990, 2019.
\newblock URL \url{https://doi.org/10.18653/v1/D19-1410}.

\bibitem[Robertson and Zaragoza(2009)]{robertson2009bm25}
Stephen Robertson and Hugo Zaragoza.
\newblock The probabilistic relevance framework: {BM25} and beyond.
\newblock \emph{Foundations and Trends in Information Retrieval}, 3\penalty0 (4):\penalty0 333--389, 2009.
\newblock URL \url{https://doi.org/10.1561/1500000019}.

\bibitem[Seemakhupt et~al.(2024)Seemakhupt, Liu, and Khan]{seemakhupt2024edgerag}
Korakit Seemakhupt, Sihang Liu, and Samira Khan.
\newblock {EdgeRAG}: Online-indexed {RAG} for edge devices.
\newblock arXiv preprint arXiv:2412.21023, 2024.
\newblock URL \url{https://arxiv.org/abs/2412.21023}.

\bibitem[Shapiro et~al.(2011)Shapiro, Pregui{\c{c}}a, Baquero, and Zawirski]{shapiro2011crdt}
Marc Shapiro, Nuno Pregui{\c{c}}a, Carlos Baquero, and Marek Zawirski.
\newblock Conflict-free replicated data types.
\newblock In \emph{Stabilization, Safety, and Security of Distributed Systems (SSS 2011)}, volume 6976 of \emph{Lecture Notes in Computer Science}, pages 386--400. Springer, 2011.
\newblock URL \url{https://doi.org/10.1007/978-3-642-24550-3_29}.

\bibitem[Teofili and Lin(2025)]{teofili2025patience}
Tommaso Teofili and Jimmy Lin.
\newblock Patience in proximity: A simple early termination strategy for {HNSW} graph traversal in approximate k-nearest neighbor search.
\newblock In \emph{Advances in Information Retrieval (ECIR 2025)}, Lecture Notes in Computer Science, pages 401--407. Springer, 2025.
\newblock URL \url{https://doi.org/10.1007/978-3-031-88714-7_39}.

\bibitem[Thakur et~al.(2021)Thakur, Reimers, R{\"u}ckl{\'e}, Srivastava, and Gurevych]{thakur2021beir}
Nandan Thakur, Nils Reimers, Andreas R{\"u}ckl{\'e}, Abhishek Srivastava, and Iryna Gurevych.
\newblock {BEIR}: A heterogenous benchmark for zero-shot evaluation of information retrieval models.
\newblock In \emph{Thirty-fifth Conference on Neural Information Processing Systems, Datasets and Benchmarks Track}, 2021.
\newblock URL \url{https://arxiv.org/abs/2104.08663}.

\bibitem[{Unum Cloud}(2026)]{usearch}
{Unum Cloud}.
\newblock {USearch}: Similarity search and clustering engine for vectors.
\newblock Software, version 2.26.6, 2026.
\newblock URL \url{https://github.com/unum-cloud/usearch}.

\bibitem[{VelesDB contributors}(2026)]{velesdb}
{VelesDB contributors}.
\newblock {VelesDB}.
\newblock Software, 2026.
\newblock URL \url{https://github.com/cyberlife-coder/VelesDB}.

\bibitem[Wang(2025)]{wang2025sprig}
Qizhi Wang.
\newblock Democratizing {GraphRAG}: Linear, {CPU}-only graph retrieval for multi-hop {QA}.
\newblock arXiv preprint arXiv:2602.23372, 2025.
\newblock URL \url{https://arxiv.org/abs/2602.23372}.

\bibitem[Wang et~al.(2025)Wang, Li, Liu, Wu, Mao, Zhao, Yan, Xu, Zhou, Stoica, Min, Zaharia, and Gonzalez]{wang2025leann}
Yichuan Wang, Zhifei Li, Shu Liu, Yongji Wu, Ziming Mao, Yilong Zhao, Xiao Yan, Zhiying Xu, Yang Zhou, Ion Stoica, Sewon Min, Matei Zaharia, and Joseph~E. Gonzalez.
\newblock {LEANN}: A low-storage vector index.
\newblock arXiv preprint arXiv:2506.08276, 2025.
\newblock URL \url{https://arxiv.org/abs/2506.08276}.

\bibitem[Zhang and Miller(2026)]{zhang2025adaef}
Chao Zhang and Ren{\'e}e~J. Miller.
\newblock Distribution-aware exploration for adaptive {HNSW} search.
\newblock \emph{Proceedings of the ACM on Management of Data}, 4\penalty0 (1):\penalty0 1--27, 2026.
\newblock URL \url{https://doi.org/10.1145/3786639}.

\bibitem[Zhao et~al.(2026)Zhao, Ma, Zhang, Lou, Liu, Liu, Cheng, Wang, and Xu]{zhao2025muse}
Xinkui Zhao, Qingyu Ma, Yifan Zhang, Hengxuan Lou, Sai Liu, Chang Liu, Guanjie Cheng, Naibo Wang, and Yueshen Xu.
\newblock {MUSE}: A heterogeneity-aware multimedia search engine for mobile {SoCs}.
\newblock In \emph{Proceedings of the 34th ACM International Conference on Multimedia}, pages 15426--15434, 2026.
\newblock URL \url{https://doi.org/10.1145/3767308.3835897}.

\end{thebibliography}
\end{document}